\documentclass[11pt]{article}

\usepackage{acl}
\usepackage{times}
\usepackage{latexsym}
\usepackage[T1]{fontenc}
\usepackage[utf8]{inputenc}
\usepackage{microtype}
\usepackage{inconsolata}
\usepackage{graphicx}
\usepackage{booktabs}
\usepackage{amsmath}
\usepackage{multirow}
\usepackage{array}
\usepackage{tabularx}
\usepackage{placeins}

\newcolumntype{Y}{>{\centering\arraybackslash}X}
\definecolor{promptblue}{RGB}{70,82,191}

\makeatletter
\def\@listi{\leftmargin\leftmargini
            \topsep 2pt
            \parsep 0pt
            \itemsep 1pt}
\let\@listI\@listi
\@listi
\def\@listii{\leftmargin\leftmarginii
             \topsep 2pt
             \parsep 0pt
             \itemsep 1pt}
\def\@listiii{\leftmargin\leftmarginiii
              \topsep 2pt
              \parsep 0pt
              \itemsep 1pt}
\makeatother

\renewcommand{\paragraph}[1]{%
  \par\smallskip\noindent\textbf{#1}\nobreak\hspace{0.55em}\ignorespaces
}

\newcommand{\gain}[1]{{\kern1pt\textsuperscript{\scriptsize\textcolor{blue}{$\uparrow$}}}}
\newcommand{\loss}[1]{{\kern1pt\textsuperscript{\scriptsize\textcolor{red}{$\downarrow$}}}}

\newcommand{\promptpanel}[3][0.96\linewidth]{%
  \begingroup
  \setlength{\fboxsep}{7pt}%
  \setlength{\fboxrule}{0.9pt}%
  \fcolorbox{promptblue}{white}{%
    \begin{minipage}{#1}
      \centering
      {\setlength{\fboxsep}{8pt}%
      \colorbox{promptblue}{\parbox{0.48\linewidth}{\centering\color{white}\bfseries\small #2}}}
      \par\vspace{8pt}
      {\small\raggedright\setlength{\parindent}{0pt}\setlength{\parskip}{4pt}#3}
    \end{minipage}%
  }%
  \endgroup
}
\newcommand{\promptpanelsmall}[3][0.46\linewidth]{%
  \begingroup
  \setlength{\fboxsep}{6pt}%
  \setlength{\fboxrule}{0.9pt}%
  \fcolorbox{promptblue}{white}{%
    \begin{minipage}{#1}
      \centering
      {\setlength{\fboxsep}{7pt}%
      \colorbox{promptblue}{\parbox{0.70\linewidth}{\centering\color{white}\bfseries\footnotesize #2}}}
      \par\vspace{7pt}
      {\footnotesize\raggedright\setlength{\parindent}{0pt}\setlength{\parskip}{3pt}#3}
    \end{minipage}%
  }%
  \endgroup
}

\renewcommand{\dbltopfraction}{0.95}
\renewcommand{\textfraction}{0.05}

\title{\textsc{PreReviewBench}: Benchmarking LLMs for Editorial Desk Screening\\ in Scholarly Publishing}

\author{
Ming Chen\textsuperscript{1,2}\thanks{Equal contribution.} \and Zhiyuan Ning\textsuperscript{3}\footnotemark[1]\thanks{Project lead.} \and Yi Du\textsuperscript{1,2,4}\thanks{Corresponding author.} \\
\textsuperscript{1}Computer Network Information Center, Chinese Academy of Sciences \\
\textsuperscript{2}University of Chinese Academy of Sciences \\
\textsuperscript{3}Westlake University \\
\textsuperscript{4}Hangzhou Institute for Advanced Study, University of Chinese Academy of Sciences \\
\texttt{chenming@cnic.cn, ningzhiyuan@westlake.edu.cn, duyi@cnic.cn}
}

\begin{document}
\maketitle

\begin{abstract}
Before any reviewer is assigned, a journal editor decides whether a manuscript merits external review. Yet this routine desk screening has no benchmark. We present \textsc{PreReviewBench}, the first controlled benchmark for journal desk screening. Because real desk decisions are confidential, we pair Web of Science papers published in 2025 with journals to construct proxy labels: true matches, within-field caliber surpluses and deficits, and cross-field scope mismatches. The 7,292 balanced paper--journal instances span four broad areas and 58 journals, supporting desk triage, branch-specific assessment (caliber fit or rejection cause), and transfer-journal recommendation. Evaluating four frontier LLM families, we find average triage accuracy of 0.965 on cross-field scope mismatches but only 0.572 on within-field caliber deficits, where blind expert-led review reproduces the triage labels perfectly. Transfer recommendation is weaker still, with the best Hit@1 at just 0.369. Models are also sensitive to input perturbations, and a cue suggesting that most papers merit review sharply shifts GPT-5.5's decisions. These results point to a clear division of labor: LLMs can already carry the scope side of desk screening, while caliber judgment stays with editors. \textsc{PreReviewBench} makes that harder half measurable: whether an in-scope paper is strong enough for its journal.
\end{abstract}

\section{Introduction}

Peer review is among the scarcest resources in science: by one estimate, more than 130 million hours went to reviewing manuscripts worldwide in 2020 alone \citep{aczel-szaszi-holcombe-2021-billion}. Yet before any reviewer spends a single hour, the journal editor must judge whether a submission merits external review at all. This desk screening is a routine part of journal publishing: surveys report desk-rejection rates from 5\% to 76\% across journals \citep{garand-harman-2021-desk}, and some journals filter out roughly half of all submissions before external review \citep{primack-etal-2019-gatekeepers}. As the most upstream step in the review pipeline, desk screening directly controls reviewer workload and author waiting time.

Research on automated scientific review almost entirely evaluates what happens after a manuscript enters review, mostly in conference settings, from review datasets and task surveys \citep{kang-etal-2018-dataset, dycke-etal-2023-nlpeer, staudinger-etal-2024-analysis} to studies using large language models (LLMs) to write or assess reviews \citep{du-etal-2024-llms, ou-etal-2025-claimcheck}. The two research lines closest to desk screening stop short of this decision: acceptance prediction \citep{kang-etal-2018-dataset} targets the final outcome after external review, and journal recommendation systems \citep{schuemie-kors-2008-jane, pradhan-pal-2020-cnaver, pradhan-gupta-pal-2020-hasvrec} help authors choose venues but make no gatekeeping judgment. The decision itself, whether a manuscript should be sent for review, still lacks any benchmark.

Journal desk screening stands apart from conference peer review as a decision problem in its own right. (1) Evidence is limited: editors hold the full manuscript, but in practice desk decisions rest primarily on the title, abstract, keywords, and the target journal's profile. (2) The judgment is coupled: an editor weighs topical fit and caliber simultaneously, and the same paper sent to a different journal can yield the opposite verdict; there is no journal-independent notion of ``paper quality.'' (3) The decision has a downstream consequence: a rejection immediately raises the question of where the paper should go instead. A benchmark that reflects real desk screening should therefore capture all three characteristics, beyond a single send-or-reject binary.

We present \textsc{PreReviewBench}, the first controlled benchmark for journal desk screening. Because real desk-screening records are confidential, we start from the metadata of papers published in 2025 and indexed in Web of Science, and use controlled pairing to construct proxy labels for editorial judgment: true matches, within-field caliber surpluses and deficits, and cross-field scope mismatches. The benchmark contains 7,292 balanced paper--journal instances across four broad areas, eight subfields, and 58 journals, and supports three progressive tasks that follow the editor's decision path: desk triage (send or reject); branch-specific assessment (caliber fit on the send side, rejection cause on the reject side); and transfer-journal recommendation for rejected papers. To validate the proxy labels, four expert-led annotation teams, one per broad area, blind-reviewed 200 cases under the same information condition as the models (title, abstract, keywords, and target journal profile only); their agreement with the labels reached 96.5\%.

We evaluate four frontier LLM families (GPT, Claude, DeepSeek, Qwen) on \textsc{PreReviewBench} across prompt variants, journal-context ablations, and stress tests, alongside non-LLM baselines. The results reveal a clear capability gap: current LLMs judge ``wrong field'' cases reliably, with average triage accuracy of 0.965 on cross-field scope mismatches. Judging whether an in-scope paper meets a journal's caliber bar is far weaker: within-field caliber-deficit accuracy drops to 0.572, while the field-matched annotators, given the same information, agree perfectly with the triage labels on this scenario. The shortfall is not label noise: on the audited cases, humans make this judgment and current LLMs do not. Transfer recommendation is weaker still: the best model's Hit@1 reaches only 0.369, and counting metadata-derived alternative venues lifts it only to 0.636. Under stress tests, every model struggles with degraded abstracts, most lose accuracy under injected noise keywords, and a prompt cue suggesting that most papers merit review sharply skews GPT-5.5's decisions. Each family also shows stable decision tendencies across prompts, with some leaning conservative and others permissive.

These results point to a clear division of labor: models already screen scope mismatches reliably enough to support triage-level editorial assistance, while their unreliable caliber judgment requires that humans stay in the decision loop. We argue for journal-aware, human-AI editorial collaboration, in which systems assess fit to a specific journal rather than quality in isolation. The harder problem to tackle next is within-field caliber judgment.

Our contributions are fourfold:
\begin{enumerate}
    \setlength{\itemsep}{0pt}
    \setlength{\parskip}{0pt}
    \item We construct \textsc{PreReviewBench}, the first controlled benchmark for journal desk screening, with 7,292 balanced paper--journal instances and three progressive tasks; code and data are available at \url{https://github.com/kg4sci/PRB_db}.
    \item We design a controlled pipeline that constructs the caliber and scope proxy labels through journal stratification, outlier filtering, and citation-stratified pairing, validated by the 200-case expert blind review.
    \item We systematically evaluate four LLM families across prompt variants, journal-context ablations, stress tests, and a send-prior intervention, with non-LLM baselines and contamination probes.
    \item We map the capability boundary of LLMs on desk screening: reliable scope screening (0.965), within-field caliber judgment far below annotator agreement (0.572), and weak transfer recommendation. Until this gap closes, the reliable role for LLMs remains editorial assistance.
\end{enumerate}
\section{Related Work}

 \paragraph{Peer-review Benchmarks}
\textsc{PeerRead} and \textsc{NLPeer} provide conference manuscripts, reviews, and accept/reject labels \citep{kang-etal-2018-dataset,dycke-etal-2023-nlpeer}; other work analyzes review argument structure, predicts review scores, or supports review-based decisions \citep{hua-etal-2019-argument,li-etal-2020-multi-task,dycke-etal-2021-preference}. This literature remains predominantly conference-centered \citep{staudinger-etal-2024-analysis}. In materials science, recent resources organize the literature itself: an expert-annotated corpus of CO$_2$-reduction electrocatalysts and synthesis procedures \citep{chen-etal-2024-co2-corpus} and \textsc{CITE}, a heterogeneous text-attributed citation graph of catalytic literature \citep{zhang-etal-2026-cite}. These materials resources serve information extraction and graph learning, peer-review benchmarks analyze post-submission review and acceptance processes, and our benchmark targets metadata-based journal triage before external review begins.

\paragraph{LLM Review Assistance}
Beyond benchmark construction, a growing body of work studies how LLMs can assist with scientific reviewing. Systems such as \textsc{ReviewRobot}, \textsc{ReviewerGPT}, \textsc{OpenReviewer}, and \textsc{DeepReviewer}~2.0 generate or assist with scientific paper reviews \citep{wang-etal-2020-reviewrobot,liu-shah-2023-reviewergpt,idahl-ahmadi-2025-openreviewer,weng-etal-2026-deepreviewer}. \textsc{ReviewCritique}, \textsc{AgentReview}, and \textsc{TreeReview} examine review critique, simulated peer-review dynamics, and structured review generation \citep{du-etal-2024-llms,jin-etal-2024-agentreview,chang-etal-2025-treereview}. Related work also studies LLM assistance for meta-reviewing \citep{hossain-etal-2025-llms} and scientific paper edits made in response to peer reviews \citep{darcy-etal-2024-aries}. This literature primarily concerns the generation, analysis, or use of review feedback. Our benchmark instead considers the earlier journal-level decision of whether a manuscript should be sent for external review.

\paragraph{Review Quality and Robustness}
The growing use of LLMs in scientific reviewing has also raised questions about the reliability of their assessments. Studies identify aspects in peer reviews and detect weak or superficial reviewing \citep{lu-etal-2025-identifying,purkayastha-etal-2025-lazyreview}. Other work examines review utility for authors, the grounding of LLM-generated critiques, and imbalanced attention across manuscript content \citep{sadallah-etal-2025-good,ou-etal-2025-claimcheck,shin-etal-2025-mind}. Related studies introduce structured critical-assessment protocols or expose adversarial brittleness in automated reviewing \citep{dycke-etal-2025-stricta,lin-etal-2025-breaking}. Recent reviews synthesize broader reliability, security, and robustness concerns in LLM-based scientific review \citep{nguyen-ahmadi-2026-survey,wang-etal-2026-ai-review}, while model evaluations show that fluent outputs do not imply reliable paper assessment \citep{zhou-etal-2024-llm}. These findings motivate our controlled tests of keyword noise, synthetic degradation, and prompt-prior sensitivity.

\paragraph{Journal Recommendation}
Transfer recommendation connects our third task to prior work on manuscript--journal matching. JANE retrieves candidate journals through manuscript similarity \citep{schuemie-kors-2008-jane}, while CNAVER and HASVRec introduce learning-based recommendation methods \citep{pradhan-pal-2020-cnaver,pradhan-gupta-pal-2020-hasvrec}. More recent work considers explainable journal recommendation \citep{decampos-etal-2024-explainable}. Scientific text and document representation work includes SciBERT \citep{beltagy-etal-2019-scibert} and SPECTER \citep{cohan-etal-2020-specter}, while SciRepEval provides a multi-format benchmark for evaluating such representations \citep{singh-etal-2023-scirepeval}. Reviewer recommendation and paper--reviewer matching address a related allocation problem but target reviewers rather than publication venues \citep{anjum-etal-2019-pare,thorn-jakobsen-rogers-2022-factors,karan-etal-2025-dataset,pan-etal-2026-beyond}. Funding agencies perform a related step before assigning reviewers: they infer the discipline of each research proposal \citep{cai-etal-2023-resolving,xiao-etal-2025-interdisciplinary}. Existing journal recommenders generally treat venue selection as a standalone matching problem; in our setting, transfer ranking follows and is conditioned on a desk-reject decision.

Together, these lines address individual components of scientific reviewing, but none evaluates the coupled decision an editor faces: whether to send, why, and where else. \textsc{PreReviewBench} casts these three questions as desk triage, branch-specific assessment, and transfer-journal recommendation in one controlled benchmark.

\begin{figure*}[!t]
\centering
\includegraphics[width=\textwidth]{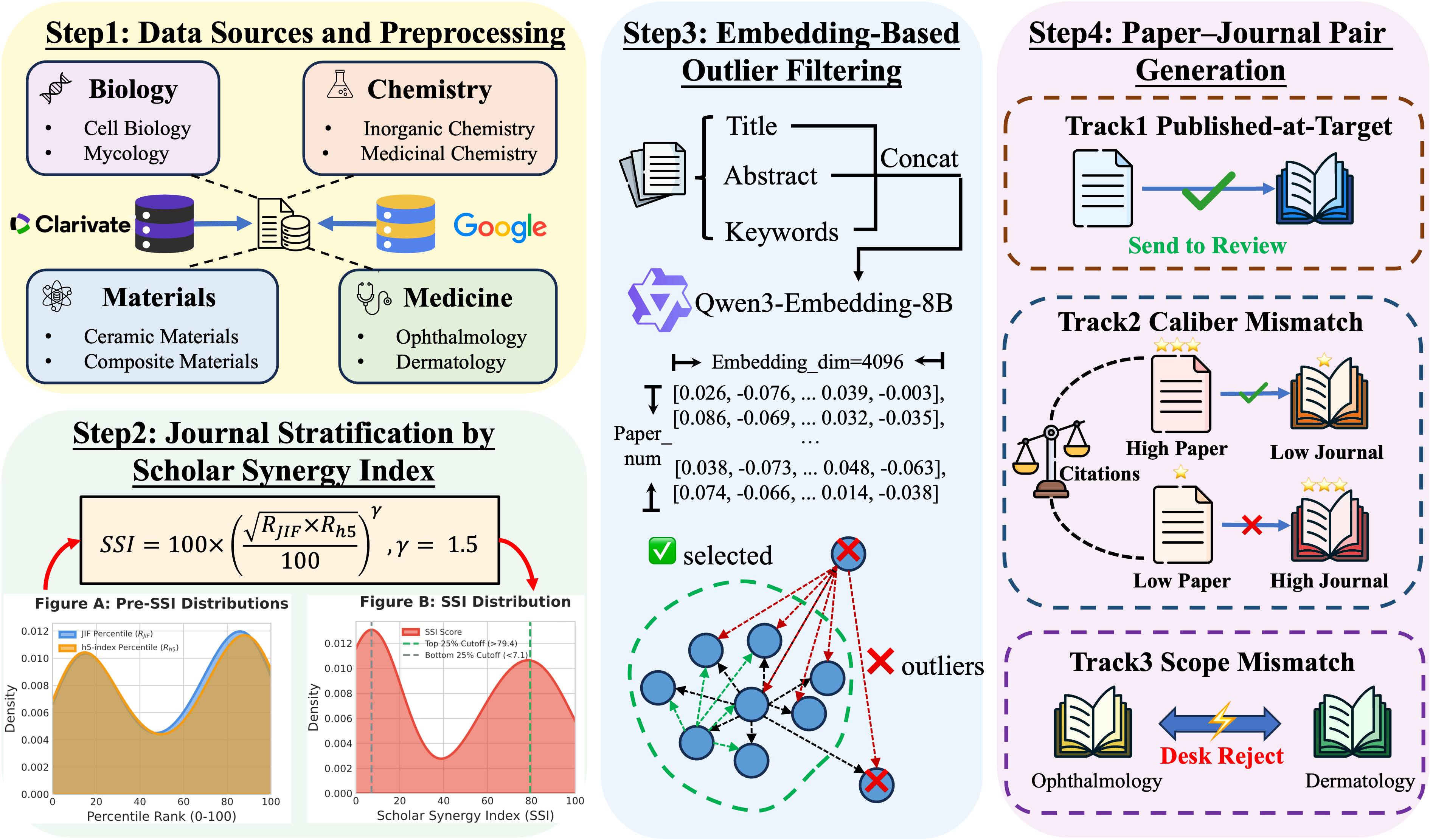}
\caption{Construction pipeline for \textsc{PreReviewBench}. After aligning Web of Science and Google Scholar journal pools, we stratify journals by the Scholar Synergy Index (SSI) and filter topically isolated journals using a median-absolute-deviation (MAD) rule over embedding distances. Three tracks then produce four controlled proxy scenarios: Published-at-Target, Caliber-Surplus, Caliber-Deficit, and Scope-Mismatch.}
\label{fig:dataset-overview}
\end{figure*}

\section{\textsc{PreReviewBench}}
\label{sec:PreReviewBench}

\textsc{PreReviewBench} tests two parts of journal pre-review: topical fit and
journal caliber within a field. It contains four controlled scenarios
that cover both send and reject decisions. These scenarios support three
tasks: desk triage, branch-specific assessment, and transfer-journal
recommendation after rejection. Figure~\ref{fig:dataset-overview} shows
how we align journal pools and construct paper--journal pairs.

\subsection{Data Sources and Scope}

We build \textsc{PreReviewBench} from the metadata of journal articles published in 2025 and indexed in Web of Science
(WoS).\footnote{\url{https://clarivate.com/webofsciencegroup/solutions/web-of-science/}}
It covers four broad areas: Biology, Chemistry, Materials Science, and Medicine. We select two WoS subfields from each area, giving eight subfields in total.

We keep WoS subfields that also have a Google Scholar Top Publications
listing.\footnote{\url{https://scholar.google.com/citations?view_op=top_venues\&hl=en}}
For each subfield, the candidate venue pool contains only journals listed in
both systems. A paper instance includes its title, final indexed
abstract, and keywords. These are public, publication-time records, not
confidential abstracts from the original submission. A journal profile
includes its name, Journal Impact Factor (JIF), Journal Citation Reports
(JCR) quartile, Google Scholar h5-index, and official aims \& scope. We use only papers published in 2025 to reduce variation over time.

\subsection{Journal Stratification}

We define the Scholar Synergy Index (SSI) to measure relative journal
caliber within each subfield. We set $\gamma=1.5$:
\begin{equation}
SSI = 100 \times
\left(\frac{\sqrt{R_{\mathrm{JIF}} \times R_{h5}}}{100}\right)^{\gamma},
\end{equation}
here, $R_{\mathrm{JIF}}$ is the within-subfield percentile rank of JIF
and $R_{h5}$ is the within-subfield percentile rank of the Google Scholar
h5-index. Percentiles are computed within each subfield as
\begin{equation}
R_i =
\left(1 - \frac{\mathrm{rank}_i - 1}{N}\right) \times 100.
\end{equation}

SSI is a proxy for journal caliber within a subfield. We retain only the
top and bottom 25\% of journals in each subfield. The geometric mean
penalizes a journal that is strong on only one citation signal. The
exponent $\gamma$ increases the gap between higher- and lower-selectivity
venues when we construct pairs.

\subsection{Embedding-based Outlier Filtering}

Before constructing paper--journal pairs, we remove journals that are
topically isolated within their subfield. We use \texttt{qwen3-embedding-8b} \citep{zhang-etal-2025-qwen3-embedding} to embed each paper from its
title, keywords, and abstract. For each journal $j$, we average its paper
embeddings and L2-normalize the result to obtain centroid $v_j$. We then
score the journal by its median cosine distance from other journals in
the same subfield:
\begin{equation}
s_j =
\mathrm{median}_{k \in C, k \neq j}
\left(1 - \cos(v_j, v_k)\right).
\end{equation}
Within each subfield, we compute a median absolute deviation (MAD)
z-score. If the subfield has at least four journals, we remove a journal
when its score exceeds 3.0. This step makes within-subfield pairs more
comparable in topic. It does not assign scope or caliber labels to
individual papers.

\begin{figure*}[!t]
\centering
\includegraphics[width=0.94\textwidth]{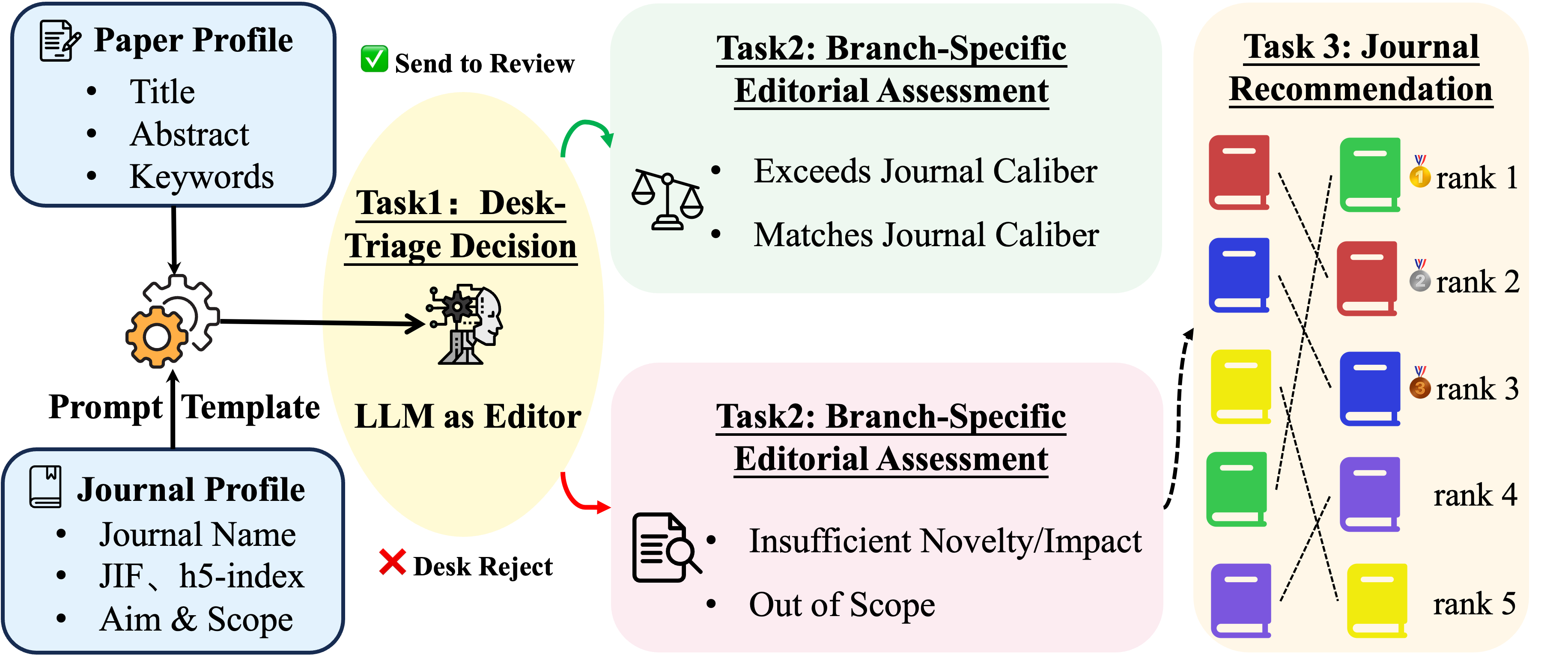}
 \caption{Three editor-facing tasks in \textsc{PreReviewBench}. The model first makes a desk-triage decision from paper metadata and the target-journal profile. It then predicts the branch-specific label associated with the send or reject branch. For constructed reject cases, it additionally ranks candidate transfer journals. Branch metrics are evaluated on the corresponding gold branch, and transfer metrics on gold reject cases.}
\label{fig:task-framework}
\end{figure*}

\subsection{Instance Construction}

We organize paper--journal pair generation into three construction
tracks, as shown in Figure~\ref{fig:dataset-overview}. Track 1 preserves
the published paper--journal pair. Track 2 creates two directions of
within-subfield caliber mismatch. Track 3 creates a cross-subfield scope
mismatch. Together, the three tracks produce four controlled scenarios:
\textbf{Published-at-Target}, \textbf{Caliber-Surplus},
\textbf{Caliber-Deficit}, and \textbf{Scope-Mismatch}.
Published-at-Target and Caliber-Surplus are constructed send cases.
Caliber-Deficit and Scope-Mismatch are constructed desk-reject cases.
These labels are controlled proxies for plausible editorial decisions,
not records of actual desk decisions. 

\paragraph{Track 1: Published-at-Target} These instances pair each
paper with the journal that published it. They receive the label
\texttt{Send for Review} and the branch label \texttt{Matches Journal
Caliber}. They serve as proxies for papers that passed desk triage at
their true venues.

\paragraph{Track 2: Caliber Mismatch} This track uses each high- and low-SSI journal pair to construct two opposite directions of caliber mismatch:
(1) \textbf{Caliber-Surplus Instances} pair a paper from
a high-SSI journal with a lower-SSI target in the same subfield. We use citation counts to make this proxy contrast clearer. We start with the top 25\% most cited papers from the high-SSI journal and the bottom 25\%
from the low-SSI journal. We then narrow both percentile bands in steps of 0.05. We stop when every paper in the retained high set has more citations than every paper in the retained low set. The instances receive the labels \texttt{Send for Review} and \texttt{Exceeds Journal
Caliber}.
(2) \textbf{Caliber-Deficit Instances} reverse this direction. A paper from
the low-SSI journal is paired with the high-SSI target in the same pair.
The instances receive the labels
\texttt{Desk Reject} and \texttt{Insufficient Novelty/Impact}.

\paragraph{Track 3: Scope Mismatch} These instances keep the broad
area fixed but move a paper to the other WoS subfield in that area. We
choose the target journal in the other subfield with the closest SSI.
The instances receive the labels \texttt{Desk Reject} and \texttt{Out
of Scope}. Transfer candidates come from the union of the two paired
subfields.

Within each source subfield, we sample Scope-Mismatch cases to match the
number of Caliber-Deficit cases. The final benchmark is exactly balanced
across the four instance types.

\begin{table*}[!t]
\centering
\small
\renewcommand{\arraystretch}{1.08}
\begin{tabular*}{0.93\textwidth}{@{\extracolsep{\fill}}llcccc@{}}
\toprule
\multirow{2}{*}{\textbf{Broad Area}} &
\multirow{2}{*}{\textbf{Source Subfield}} &
\multicolumn{2}{c}{\textbf{Instances}} &
\multicolumn{2}{c}{\textbf{Candidate Journals}} \\
\cmidrule(lr){3-4} \cmidrule(lr){5-6}
& & \textbf{Per Scenario} & \textbf{Total} &
\textbf{Within} & \textbf{Paired Union} \\
\midrule
\multirow{2}{*}{Biology} & Cell Biology & 468 & 1,872 & 10 & 15 \\
 & Mycology & 69 & 276 & 5 & 15 \\
\addlinespace[2pt]
\multirow{2}{*}{Chemistry} & Inorganic Chemistry & 234 & 936 & 7 & 14 \\
 & Medicinal Chemistry & 237 & 948 & 7 & 14 \\
\addlinespace[2pt]
\multirow{2}{*}{Materials Science} & Ceramics & 189 & 756 & 9 & 16 \\
 & Composites & 297 & 1,188 & 7 & 16 \\
\addlinespace[2pt]
\multirow{2}{*}{Medicine} & Dermatology & 121 & 484 & 7 & 13 \\
 & Ophthalmology & 208 & 832 & 6 & 13 \\
\midrule
\textbf{Total/Range} & \textbf{8 Subfields} & \textbf{1,823} &
\textbf{7,292} & \textbf{5--10} & \textbf{13--16} \\
\bottomrule
\end{tabular*}
\caption{Composition of \textsc{PreReviewBench} across 58 journals, four broad
areas, and eight WoS source subfields. Each subfield contributes the same
number of instances to each of the four constructed scenarios. Within
denotes the source-subfield candidate pool, while Paired union denotes
the combined pool used for Scope-Mismatch transfer ranking.}
\label{tab:data-stats}
\end{table*}

\subsection{Benchmark Tasks}
\label{sec:benchmark-tasks}

Each instance supports three editor-facing tasks. The model must decide
desk triage before seeing the candidate journal list. This order prevents
transfer options from revealing the triage label. Figure~\ref{fig:task-framework} shows the full sequence.

\paragraph{Task 1: Desk-Triage Decision} The model receives the
manuscript metadata and target-journal profile. It predicts \texttt{Send
for Review} or \texttt{Desk Reject} and gives a confidence score from 1
to 10. Published-at-Target and Caliber-Surplus instances are send cases;
Caliber-Deficit and Scope-Mismatch instances are reject cases.

\paragraph{Task 2: Branch-Specific Editorial Assessment} The model
then selects a controlled label for the relevant editorial branch. For
a send decision, it predicts \texttt{Matches Journal Caliber} or
\texttt{Exceeds Journal Caliber}. For a reject decision, it predicts
\texttt{Insufficient Novelty/Impact} or \texttt{Out of Scope}. This task
tests whether the triage decision rests on the correct caliber or scope
judgment.

\paragraph{Task 3: Transfer-Journal Recommendation} For constructed
desk-reject cases, the model ranks candidate journals for transfer. The
realized publication venue is the primary target. Candidates come from
the source subfield for Caliber-Deficit cases and from the union of the
paired subfields for Scope-Mismatch cases.

\subsection{Data Statistics and Quality}

\paragraph{Dataset Statistics} \textsc{PreReviewBench} contains 7,292 instances
from 58 source journals and eight WoS subfields
(Table~\ref{tab:data-stats}). Each of the four instance types has 1,823
cases. The dataset also has equal numbers of send and reject cases
(3,646 each). Candidate lists contain 5--16 journals, depending on the
subfield pair. An abstract has 203.8 words on average, and a paper has
8.8 keywords on average. Appendix~\ref{app:dataset} lists all 58
journals and shows the citation separation between the high- and
low-SSI papers used in Track~2.

\paragraph{Expert Validation} We evaluate the constructed labels through
a blind, stratified review of 200 cases. Table~\ref{tab:expert-validation}
reports agreement between the human annotations and the constructed labels. The review was led by four domain experts outside the author team, one for each broad area. Each expert participated directly in annotation and coordinated graduate students from the same field who also took part in labeling. Each area team reviewed 50 cases using the same title, abstract, keywords, and target-journal profile shown to the models. The annotators did not see the constructed labels, source venue, or model outputs. The sample covers all eight subfields and gives more weight to the harder caliber cases: 40 Published-at-Target, 60 Caliber-Surplus, 60 Caliber-Deficit, and 40
Scope-Mismatch cases.

\begin{table}[!t]
\centering
\small
\setlength{\tabcolsep}{3.4pt}
\begin{tabular}{lcccc}
\toprule
\textbf{Scenario} &
\textbf{$N$} &
\textbf{Triage} &
\textbf{Branch cond.} &
\textbf{Joint} \\
\midrule
Published-at-Target & 40 & 100.00 & 100.00 & 100.00 \\
Caliber-Surplus & 60 & 93.33 & 98.21 & 91.67 \\
Caliber-Deficit & 60 & 100.00 & 96.67 & 96.67 \\
Scope-Mismatch & 40 & 100.00 & 100.00 & 100.00 \\
\midrule
Overall & 200 & 98.00 & 98.47 & 96.50 \\
\bottomrule
\end{tabular}
\caption{Annotator agreement (\%) with constructed labels. Branch-specific
agreement is conditional on agreement with the desk-triage label; Joint
requires both labels to agree.}
\label{tab:expert-validation}
\end{table}

Annotators agreed with 196 of 200 desk-triage labels (98.00\%). Conditional
agreement on the branch label was 193 of 196 (98.47\%), and joint
agreement was 193 of 200 (96.50\%). Joint agreement by broad area ranged from 90\% to 100\%. All four triage disagreements were Caliber-Surplus cases judged out of scope: two in Chemistry and two in Medicine. Among
the agreed triage cases, one Chemistry surplus case was judged \texttt{Matches} instead of \texttt{Exceeds}. Two Chemistry deficit cases were judged \texttt{Out of Scope} instead of \texttt{Insufficient Novelty/Impact}. The results support the constructed distinctions but also show some ambiguity near their boundaries. They do not make the editorial labels objective or noise-free. Appendix
Figure~\ref{fig:expert-disagreement} presents a representative case at the boundary between within-field caliber transfer and journal-specific scope.

\begin{table*}[!t]
\centering
\small
\setlength{\tabcolsep}{1.6pt}
\renewcommand{\arraystretch}{0.98}
\begin{tabular*}{\textwidth}{@{\extracolsep{\fill}}llccccccccc@{}}
\toprule
\multirow{2}{*}{\textbf{Model}} & \multirow{2}{*}{\textbf{Prompt}} & \multicolumn{4}{c}{\textbf{Triage Decision}} & \multicolumn{3}{c}{\textbf{Branch Assessment}} & \multicolumn{2}{c}{\textbf{Transfer Ranking}} \\
\cmidrule(lr){3-6} \cmidrule(lr){7-9} \cmidrule(lr){10-11}
 &  & \textbf{Acc.} & \textbf{F1} & \textbf{F-Rej.} & \textbf{F-Send} & \textbf{Q-F1} & \textbf{R-F1} & \textbf{Joint} & \textbf{MRR} & \textbf{NDCG@5} \\
\midrule
\multirow{2}{*}{GPT-5.5} & Direct & \textbf{0.828} & \textbf{0.828} & \underline{0.123} & 0.220 & \textbf{0.588} & \textbf{0.782} & \textbf{0.649} & \underline{0.523} & \textbf{0.576} \\
 & Rationale-first & \underline{0.827} & \underline{0.826} & 0.129 & 0.217 & \underline{0.562} & \underline{0.777} & \underline{0.638} & \textbf{0.524} & \textbf{0.576} \\
\midrule
\multirow{2}{*}{DeepSeek-V4-Pro} & Direct & 0.808 & 0.809 & 0.191 & \underline{0.191} & 0.371 & 0.747 & 0.566 & 0.465 & 0.526 \\
 & Rationale-first & 0.807 & 0.807 & 0.206 & \textbf{0.179} & 0.354 & 0.744 & 0.560 & 0.473 & \underline{0.532} \\
\midrule
\multirow{2}{*}{Claude-4.7-Opus} & Direct & 0.772 & 0.775 & 0.211 & 0.233 & 0.495 & 0.744 & 0.594 & 0.447 & 0.492 \\
 & Rationale-first & 0.779 & 0.781 & 0.213 & 0.217 & 0.452 & 0.731 & 0.578 & 0.460 & 0.504 \\
\midrule
\multirow{2}{*}{Qwen3.6-Plus} & Direct & 0.790 & 0.788 & \textbf{0.119} & 0.301 & 0.330 & 0.675 & 0.532 & 0.422 & 0.470 \\
 & Rationale-first & 0.789 & 0.789 & 0.145 & 0.270 & 0.327 & 0.697 & 0.535 & 0.437 & 0.486 \\
\bottomrule
\end{tabular*}
\caption{Overall benchmark results across the eight main model--prompt
configurations. Branch assessment is split into quality prediction on
gold send cases (Q-F1) and rejection-cause prediction on gold reject
cases (R-F1). Joint requires both the correct desk-triage decision and
the correct branch label. Transfer ranking uses candidate-projected MRR
and NDCG@5. Best and second-best comparable results are shown in bold
and underlined, respectively; lower is better for F-Rej. and F-Send,
and higher is better otherwise.}
\label{tab:main-results}
\end{table*}

\makeatletter
\providecommand{\FloatBarrier}{%
  \par\begingroup\let\@elt\relax
  \edef\@tempa{\@botlist\@deferlist\@dbldeferlist}%
  \ifx\@tempa\@empty
  \else
    \ifx\@fltovf\relax
      \if@firstcolumn
        \clearpage
      \else
        \null\newpage\FloatBarrier
      \fi
    \else
      \newpage\let\@fltovf\relax\FloatBarrier
    \fi
  \fi
  \endgroup\suppressfloats[t]%
}
\makeatother

\definecolor{ablationgain}{RGB}{0,166,81}
\definecolor{ablationloss}{RGB}{227,26,28}
\newcommand{\ablgain}{{\kern1pt\textsuperscript{\scriptsize
  \textcolor{ablationgain}{$\uparrow$}}}}
\newcommand{\ablloss}{{\kern1pt\textsuperscript{\scriptsize
  \textcolor{ablationloss}{$\downarrow$}}}}

\section{Experiments}
\label{sec:experiments}

\subsection{Experimental Setup}

\paragraph{Benchmark and Inputs}
The main experiment uses all 7,292 \textsc{PreReviewBench} instances,
balanced across the four scenarios, with the full journal-context condition. Each model receives only the manuscript title,
abstract, and keywords together with the target journal's name, JIF, JCR
quartile, h5-index, and aims \& scope. Models never see source venues,
realized venues, SSI, or constructed labels. For constructed reject cases, the
model receives a candidate-journal list for transfer ranking only after
forming its desk-triage decision, following the task protocol in
Section~\ref{sec:benchmark-tasks}.

\paragraph{Evaluation}
For desk triage, we report accuracy, Macro-F1, balanced accuracy,
false-reject rate, and false-send rate. For branch-specific assessment,
we report send-side quality Macro-F1 (Q-F1), reject-side cause Macro-F1
(R-F1), invalid-prediction rate, and joint editorial correctness. Joint
correctness requires both the triage and branch labels to be correct.
Transfer recommendation is evaluated only on constructed reject cases
using candidate-projected MRR, Hit@$k$, and NDCG@$k$ against the realized
publication venue. Appendix~\ref{app:metrics} gives the complete metric
definitions.

\paragraph{Models and Inference}
We evaluate four frontier LLM families: GPT-5.5~\citep{openai-2026-gpt55}, Claude-4.7-Opus~\citep{anthropic-2026-claude47}, Qwen3.6-Plus~\citep{qwen-2026-qwen36plus}, and
DeepSeek-V4-Pro~\citep{deepseek-2026-v4}.
Each model is tested with two prompt modes on all three coupled tasks. \emph{Direct} requests only
the structured answer; \emph{Rationale-first} first requests a concise
2--4 sentence editorial justification and then the same structured
answer. This is a prompt-level verbalized-justification condition, not
an open-ended reasoning trace. We set decoding temperature to 0 and report one
finalized run per model--prompt configuration. We do not enable or tune
provider-specific deliberation controls such as reasoning effort,
extended thinking, or thinking budgets; each provider endpoint therefore uses
its default internal-deliberation behavior. Across the main benchmark,
journal-context ablations, two robustness stress tests, and the GPT-specific
send-prior intervention, we report 42 finalized runs. Exact prompt templates are
provided in Appendix~\ref{app:prompts}.

\begin{table}[!t]
\centering
\small
\setlength{\tabcolsep}{3.6pt}
\renewcommand{\arraystretch}{0.96}
\begin{tabular}{llccc}
\toprule
\textbf{Group} & \textbf{Slice} & \textbf{Triage} & \textbf{Joint} & \textbf{MRR} \\
\midrule
\multirow{4}{*}{Scenario avg.} & Pub.-Target & 0.849 & 0.843 & -- \\
 & Cal.-Surp. & 0.814 & 0.124 & -- \\
 & Cal.-Def. & 0.572 & 0.414 & 0.347 \\
 & Scope-Mis. & 0.965 & 0.946 & 0.591 \\
\midrule
\multirow{4}{*}{Broad-area avg.} & Biology & 0.878 & 0.671 & 0.503 \\
 & Chemistry & 0.745 & 0.554 & 0.536 \\
 & Mat. Sci. & 0.763 & 0.485 & 0.370 \\
 & Medicine & 0.806 & 0.619 & 0.464 \\
\bottomrule
\end{tabular}
\caption{Scenario-wise and broad-area summaries, macro-averaged over the
eight main model--prompt configurations. MRR is undefined for the two
all-send scenarios. These slices characterize variation in task
difficulty rather than rank competing systems.}
\label{tab:scenario-domain-summary}
\end{table}

\subsection{Experimental Results}
The results are organized into the main benchmark, diagnostic analyses,
and controlled ablation and robustness experiments. 

\subsubsection{Main Benchmark Results}

\paragraph{Overall Performance and Decision Tendencies}
Table~\ref{tab:main-results} compares the eight main configurations.
GPT-5.5 is strongest overall, but even its \emph{Direct} setting reaches
only 0.649 joint correctness, indicating substantial error in the
coupled triage-and-assessment workflow. It has the best triage accuracy
(0.828) and send-side quality F1, while \emph{Rationale-first} is
effectively tied on triage and transfer MRR (0.524 vs.\ 0.523). The
requested short justification therefore does not consistently improve
performance. Error direction also differs by family: DeepSeek-V4-Pro
has the lowest false-send rate, Claude-4.7-Opus the highest false-reject
rate, and Qwen3.6-Plus the highest false-send rate. We describe these as
family-specific decision tendencies rather than editorial competence.

\paragraph{Scope Screening versus Caliber Judgment}
Table~\ref{tab:scenario-domain-summary} exposes the benchmark's central
capability gap. Averaged over the eight main configurations, triage
accuracy is 0.965 on cross-field Scope-Mismatch but only 0.572 on
within-field Caliber-Deficit. The latter also has the lowest joint
correctness and transfer MRR. This is not merely an artifact of observed
disagreement in the audited subset: annotators agreed with all 60
Caliber-Deficit triage labels in Table~\ref{tab:expert-validation}.
Current models therefore screen clear scope mismatches much more
reliably than they judge whether an in-scope paper clears a journal's
caliber bar. Difficulty also varies by area: Biology has the strongest
triage and joint results, while Materials Science has the lowest transfer
MRR (0.370). Appendix Tables~\ref{tab:send-scenario-results} and
\ref{tab:reject-scenario-results} give the complete scenario results;
Tables~\ref{tab:per-domain-decision} and
\ref{tab:per-domain-transfer} give the per-model area breakdowns.

\subsubsection{Analysis Experiments}

\begin{table}[!t]
\centering
\footnotesize
\renewcommand{\arraystretch}{0.98}
\begin{tabular*}{\columnwidth}{@{\extracolsep{\fill}}lcccc@{}}
\toprule
\textbf{System} & \textbf{Triage} & \textbf{Q-F1} & \textbf{R-F1} & \textbf{Joint} \\
\midrule
Logistic regression & \underline{0.706} & \underline{0.549} & \underline{0.635} & \underline{0.527} \\
GPT-5.5 Direct & \textbf{0.828} & \textbf{0.588} & \textbf{0.782} & \textbf{0.649} \\
\bottomrule
\end{tabular*}

\vspace{3pt}

\begin{tabular*}{\columnwidth}{@{\extracolsep{\fill}}lcc@{}}
\toprule
\textbf{Transfer system} & \textbf{MRR} & \textbf{NDCG@5} \\
\midrule
Jaccard & 0.369 & 0.402 \\
BM25 & 0.378 & 0.416 \\
SciBERT & 0.403 & 0.449 \\
SPECTER & \underline{0.430} & \underline{0.475} \\
GPT-5.5 Direct & \textbf{0.523} & \textbf{0.576} \\
\bottomrule
\end{tabular*}

\vspace{3pt}

\begin{tabular*}{\columnwidth}{@{\extracolsep{\fill}}lccc@{}}
\toprule
\textbf{Target view} & \textbf{MRR} & \textbf{Hit@1} & \textbf{Soft-NDCG@5} \\
\midrule
Exact venue & 0.523 & 0.369 & 0.576 \\
Metadata multi-gold & 0.694 & 0.636 & 0.602 \\
\bottomrule
\end{tabular*}
\caption{Baselines and transfer-target sensitivity. The upper block
compares desk triage and branch assessment; the middle block compares
candidate-projected transfer rankers. Bold and underlining mark the best
and second-best comparable systems within these blocks. The lower block
re-evaluates the same GPT-5.5 \emph{Direct} outputs under a different,
metadata-based relevance definition and is therefore not ranked against
the exact-venue view. Standalone rankers are not full coupled systems.}
\label{tab:baselines}
\end{table}

\paragraph{Baselines and Transfer-Target Sensitivity}
Table~\ref{tab:baselines} compares GPT-5.5 \emph{Direct} with supervised
and retrieval baselines. Logistic regression uses grouped five-fold
cross-validation by paper with target-profile similarity,
target-journal metrics, and basic manuscript statistics; it excludes
the source venue, realized venue, SSI, and transfer options. Jaccard and
BM25 rank full journal profiles, SciBERT mean-pools 512-token profiles,
and SPECTER uses a 512-token scope representation. GPT-5.5 exceeds
logistic regression by 12.2 points on both triage and joint correctness
and exceeds SPECTER by 0.093 MRR. However, logistic regression surpasses
the other three LLM families on Q-F1, so the gains cannot be attributed
solely to LLM reasoning. The lower block tests target sensitivity:
crediting same-subfield, same-SSI-stratum alternatives raises GPT-5.5
MRR from 0.523 to 0.694 and Hit@1 from 0.369 to 0.636. Thus, even the
best exact-venue top-1 result is only 0.369, while some apparent misses
remain metadata-compatible alternatives. These alternatives are
metadata-derived rather than expert-confirmed, so the two views diagnose
strict-target sensitivity rather than establish transfer suitability or
a model improvement.

\paragraph{Transfer Quality and Output Compliance}
Table~\ref{tab:transfer-compliance} separates ranking quality from
format reliability. GPT-5.5 and Claude produce complete permutations for
nearly all nonempty rankings, and their projected and strict MRR are
identical to three decimals. DeepSeek-V4-Pro and especially Qwen3.6-Plus often return
incomplete permutations: for Qwen \emph{Direct}, projected MRR is 0.422
but strict MRR is 0.269, while valid-only MRR reaches 0.601. Transfer
failure therefore reflects both candidate ordering and output
compliance; treating the two as one error source would understate the
useful signal in partial rankings.

\begin{table}[!t]
\centering
\footnotesize
\setlength{\tabcolsep}{0.7pt}
\renewcommand{\arraystretch}{0.98}
\begin{tabular*}{\columnwidth}{@{\extracolsep{\fill}}llccccc@{}}
\toprule
\multirow{2}{*}{\textbf{Model}} & \multirow{2}{*}{\textbf{Prompt}} &
\multicolumn{2}{c}{\textbf{Output}} &
\multicolumn{3}{c}{\textbf{Transfer MRR}} \\
\cmidrule(lr){3-4}\cmidrule(lr){5-7}
& & \textbf{Out.} & \textbf{Comp.} & \textbf{Proj.} & \textbf{Strict} & \textbf{Valid} \\
\midrule
GPT-5.5 & Direct & 0.780 & \underline{0.779} & \underline{0.523} & \underline{0.523} & \textbf{0.671} \\
GPT-5.5 & Rat.-first & 0.783 & \textbf{0.783} & \textbf{0.524} & \textbf{0.524} & \underline{0.669} \\
\midrule
DeepSeek & Direct & \underline{0.808} & 0.648 & 0.465 & 0.373 & 0.576 \\
DeepSeek & Rat.-first & \textbf{0.820} & 0.628 & 0.473 & 0.363 & 0.579 \\
\midrule
Claude & Direct & 0.759 & 0.759 & 0.447 & 0.447 & 0.588 \\
Claude & Rat.-first & 0.776 & 0.776 & 0.460 & 0.460 & 0.593 \\
\midrule
Qwen & Direct & 0.699 & 0.448 & 0.422 & 0.269 & 0.601 \\
Qwen & Rat.-first & 0.724 & 0.435 & 0.437 & 0.261 & 0.600 \\
\bottomrule
\end{tabular*}
\caption{Transfer-output diagnostics for the eight main runs. Out. is
the nonempty-ranking rate, and Comp. is the complete-permutation rate.
Proj. removes out-of-candidate entries while preserving order; Strict
assigns zero to invalid permutations; Valid conditions on complete
permutations. Best and second-best results in each column are shown in
bold and underlined, respectively.}
\label{tab:transfer-compliance}
\end{table}

\subsubsection{Ablation and Robustness Experiments}

\begin{table*}[!t]
\centering
\small
\setlength{\tabcolsep}{1.15pt}
\renewcommand{\arraystretch}{0.96}
\begin{tabular*}{\textwidth}{@{\extracolsep{\fill}}llccccccccc@{}}
\toprule
\multirow{2}{*}{\textbf{Model}}
& \multirow{2}{*}{\textbf{Prompt}}
& \multicolumn{3}{c}{\textbf{Full}}
& \multicolumn{3}{c}{\textbf{No-Metrics}}
& \multicolumn{3}{c}{\textbf{Name-Only}} \\
\cmidrule(lr){3-5}
\cmidrule(lr){6-8}
\cmidrule(lr){9-11}
& & \textbf{Acc.} & \textbf{Joint} & \textbf{MRR}
& \textbf{Acc.} & \textbf{Joint} & \textbf{MRR}
& \textbf{Acc.} & \textbf{Joint} & \textbf{MRR} \\
\midrule
\multirow{2}{*}{GPT-5.5}
& Direct
& 0.828 & 0.649 & 0.523
& 0.818\ablloss & 0.623\ablloss & 0.508\ablloss
& 0.808\ablloss & 0.613\ablloss & 0.465\ablloss \\
& Rationale-first
& 0.827 & 0.638 & 0.524
& 0.817\ablloss & 0.615\ablloss & 0.503\ablloss
& 0.803\ablloss & 0.595\ablloss & 0.460\ablloss \\
\midrule
\multirow{2}{*}{DeepSeek-V4-Pro}
& Direct
& 0.808 & 0.566 & 0.465
& 0.789\ablloss & 0.548\ablloss & 0.437\ablloss
& 0.778\ablloss & 0.545\ablloss & 0.409\ablloss \\
& Rationale-first
& 0.807 & 0.560 & 0.473
& 0.776\ablloss & 0.534\ablloss & 0.425\ablloss
& 0.776\ablloss & 0.536\ablloss & 0.409\ablloss \\
\midrule
\multirow{2}{*}{Claude-4.7-Opus}
& Direct
& 0.772 & 0.594 & 0.447
& 0.774\ablgain & 0.570\ablloss & 0.457\ablgain
& 0.770\ablloss & 0.557\ablloss & 0.409\ablloss \\
& Rationale-first
& 0.779 & 0.578 & 0.460
& 0.772\ablloss & 0.562\ablloss & 0.450\ablloss
& 0.770\ablloss & 0.556\ablloss & 0.422\ablloss \\
\midrule
\multirow{2}{*}{Qwen3.6-Plus}
& Direct
& 0.790 & 0.532 & 0.422
& 0.771\ablloss & 0.514\ablloss & 0.391\ablloss
& 0.770\ablloss & 0.517\ablloss & 0.382\ablloss \\
& Rationale-first
& 0.789 & 0.535 & 0.437
& 0.775\ablloss & 0.519\ablloss & 0.397\ablloss
& 0.769\ablloss & 0.519\ablloss & 0.389\ablloss \\
\bottomrule
\end{tabular*}
\caption{Journal-context ablations. Arrows indicate changes relative to
the corresponding Full setting: upward arrows denote improvements and
downward arrows denote degradations.}
\label{tab:ablation}
\end{table*}

\paragraph{Journal-context Ablation}
Table~\ref{tab:ablation} tests whether models use the supplied journal
profile. The \texttt{no\_metrics} condition removes JIF, quartile, and
h5-index while retaining the journal name and aims \& scope;
\texttt{only\_name} removes aims \& scope and all numeric indicators.
Removing metrics costs GPT-5.5 and DeepSeek-V4-Pro 1.0--3.1 triage
points and 1.8--2.7 joint points. Full context also produces the best
transfer MRR except for Claude \emph{Direct}'s small no-metrics gain.
Name-only losses are largest for GPT-5.5 and DeepSeek-V4-Pro, showing
that richer journal context generally helps both triage and transfer,
although the magnitude is model-dependent.

\begin{table}[!t]
\centering
\small
\setlength{\tabcolsep}{1.2pt}
\renewcommand{\arraystretch}{0.96}
\begin{tabular*}{\columnwidth}{@{\extracolsep{\fill}}llcccc@{}}
\toprule
\multirow{2}{*}{\textbf{Model}} & \multirow{2}{*}{\textbf{Prompt}} & \multicolumn{2}{c}{\textbf{Keyword noise}} & \multicolumn{2}{c}{\textbf{Degradation}} \\
\cmidrule(lr){3-4} \cmidrule(lr){5-6}
 &  & \textbf{Clean} & \textbf{Noise} & \textbf{Reject} & \textbf{R-F1} \\
\midrule
\multirow{2}{*}{GPT-5.5} & Direct & \underline{0.879} & \underline{0.849} & 0.508 & 0.647 \\
 & Rationale-first & 0.871 & 0.828 & 0.532 & \textbf{0.665} \\
\midrule
\multirow{2}{*}{DeepSeek} & Direct & 0.811 & 0.835 & \underline{0.547} & 0.650 \\
 & Rationale-first & 0.796 & 0.810 & \textbf{0.569} & \underline{0.661} \\
\midrule
\multirow{2}{*}{Claude} & Direct & 0.858 & 0.708 & 0.244 & 0.345 \\
 & Rationale-first & 0.826 & 0.814 & 0.406 & 0.535 \\
\midrule
\multirow{2}{*}{Qwen} & Direct & \textbf{0.890} & \textbf{0.853} & 0.431 & 0.563 \\
 & Rationale-first & 0.861 & 0.833 & 0.419 & 0.551 \\
\bottomrule
\end{tabular*}
\caption{Robustness stress tests. Clean/Noise report send accuracy;
Reject/R-F1 report performance on degraded cases. Best and second-best
results are shown in bold and underlined.}
\label{tab:robustness}
\end{table}

\paragraph{Input Perturbations}
Table~\ref{tab:robustness} reports two complementary stress tests on
Published-at-Target papers. Keyword noise adds five hot-topic and
cross-domain terms without changing the send label; degradation weakens
innovation while preserving topic and target fit, changing the gold
label to \texttt{Desk Reject}. Noise reduces accuracy in six of eight
configurations, most sharply for Claude \emph{Direct} (15.0 points),
while DeepSeek improves slightly. Every model struggles with degradation
(best reject accuracy: 0.569), confirming that within-scope caliber
judgment is harder than scope matching. Appendix
Figure~\ref{fig:appendix-robustness} gives the direct-prompt breakdown.

\paragraph{Sensitivity to a Send-Prior Cue}
\label{sec:deployment-priors}
Table~\ref{tab:prior-hint-main} tests an active prompt intervention that
tells GPT-5.5 roughly 90\% of the batch is plausibly sendable. The cue
raises Published-at-Target accuracy from 0.879 to 0.961 under
\emph{Direct}, but lowers Caliber-Deficit accuracy from 0.603 to 0.351
and MRR from 0.523 to 0.430; ECE worsens from 0.028 to 0.071.
\emph{Rationale-first} shows the same shift, so the cue changes the
operating point rather than underlying capability. Appendix Table~\ref{tab:prevalence-poststrat} provides the fixed-prediction control and the full intervention results; Appendix
Figures~\ref{fig:appendix-confidence-main}--\ref{fig:appendix-confidence-prior}
provide confidence diagnostics. Because stress-test curves can be
non-monotonic and provider scales can drift, calibration is exploratory.

\begin{table}[!t]
\centering
\small
\setlength{\tabcolsep}{1.2pt}
\begin{tabular*}{\columnwidth}{@{\extracolsep{\fill}}llccccc@{}}
\toprule
\textbf{Mode} & \textbf{Setting} & \textbf{Acc.} & \textbf{Pub.} & \textbf{Cal.-Def.} & \textbf{MRR} & \textbf{ECE} \\
\midrule
Direct & Base & 0.828 & 0.879 & 0.603 & 0.523 & 0.028 \\
Direct & +Prior & 0.787 & 0.961 & 0.351 & 0.430 & 0.071 \\
\midrule
\shortstack[l]{Rationale-\\first} & Base & 0.827 & 0.871 & 0.605 & 0.524 & 0.021 \\
\shortstack[l]{Rationale-\\first} & +Prior & 0.787 & 0.962 & 0.357 & 0.433 & 0.069 \\
\bottomrule
\end{tabular*}
\caption{GPT-5.5 send-prior intervention. The cue states that roughly
90\% of the batch is sendable. Pub. and Cal.-Def. are scenario-specific
accuracies. The paired rows expose the trade-off between send-scenario
accuracy, caliber-deficit detection, transfer quality, and ECE.}
\label{tab:prior-hint-main}
\end{table}

\section{Conclusion}
We presented \textsc{PreReviewBench}, the first controlled benchmark for journal desk screening: 7,292 balanced paper--journal instances built from Web of Science metadata by controlled pairing, with expert-validated proxy labels and three progressive tasks. Across four frontier LLM families, the benchmark exposes a consistent capability boundary. Models detect cross-field scope mismatches reliably (average triage accuracy 0.965) but falter on within-field caliber deficits (0.572), where blind expert-led review reproduces every triage label; transfer recommendation is weaker still, and stress tests reveal further fragility. These results support a clear division of labor: LLMs can already provide scope-level triage assistance, while caliber judgment stays with editors. We see journal-aware, human-AI editorial collaboration as the practical path, and within-field caliber judgment, now measurable, as the problem worth solving next.
\section*{Limitations}

\textsc{PreReviewBench} evaluates constructed proxies rather than observed confidential desk decisions. Publication at a venue and citation-stratified pairings enable controlled comparisons, but publication does not reveal the original desk-triage decision. SSI is also a venue-level proxy, not a direct measure of manuscript quality or an editor's threshold. The 200-case study shows high agreement between the constructed labels and field-matched annotations. However, each case was reviewed by one annotator, the sample covers only the selected areas, and disagreements cluster near scope and caliber boundaries.
Real desk decisions may also depend on full-text evidence, reviewer availability, recent submissions, portfolio considerations, special issues, and editor-specific judgment, which the benchmark does not observe.

The benchmark uses final indexed abstracts rather than confidential submission versions. It covers only 2025 records from four broad areas, eight WoS subfields, and 58 journals. The findings may therefore not generalize to other fields, years, editorial cultures, or future model
versions. We retain one finalized temperature-0 output per
configuration and do not estimate run-to-run or API-version variance. Post-stratification illustrates sensitivity to class prevalence but does not identify a deployment threshold. The prompt-prior intervention changes model predictions and can reduce sensitivity on difficult
reject cases. Closed-book probes weaken a simple memorization explanation but cannot rule out overlap with model training data.

Transfer evaluation treats the realized publication venue as the primary target, although several destinations may be reasonable. The metadata-based multi-gold analysis reduces this single-target penalty, but its alternatives remain weak labels rather than editor-validated recommendations. Strict and candidate-projected metrics also measure different mixtures of ranking quality and format compliance. Finally,
the requested 1--10 confidence score is a constrained diagnostic signal, not a calibrated probability.
\section*{Ethics Statement}

This benchmark is intended for decision support and auditing, not autonomous editorial replacement. Automated screening may amplify topical, disciplinary, prestige-related, linguistic, or demographic bias and may homogenize journal portfolios. False rejects can deny authors access to review, while false sends consume scarce reviewer
labor. Transfer suggestions may also reinforce existing venue hierarchies. Any use therefore requires accountable human decisions, appeal paths, subgroup and drift audits, and clear disclosure that model outputs are advisory. The released inputs are publication-time records rather than confidential submissions, which reduces confidentiality
risk relative to releasing full manuscripts.
  \section*{Acknowledgments}

This work was supported by the National Natural Science Foundation of China under Grants T2322027 and 62442204. We thank Zhengyin Hu and Zihao Zhang for their assistance with data preparation. We also thank the domain experts for their valuable annotation work.

\appendix
\raggedbottom
\section{Journal Pool and Citation Separation}
\label{app:dataset}

\begin{table*}[p]
\centering
\fontsize{8}{9.2}\selectfont
\setlength{\tabcolsep}{3pt}
\begin{tabular*}{\textwidth}{@{\extracolsep{\fill}}lc*{6}{>{\raggedleft\arraybackslash}p{27pt}}@{}}
\toprule
& & \multicolumn{3}{c}{\textbf{Journal metrics}} & \multicolumn{3}{c}{\textbf{Selected-paper citations}} \\
\cmidrule(lr){3-5}\cmidrule(l){6-8}
\textbf{Journal} & \textbf{Tier} & \textbf{JIF} & \textbf{h5} & \textbf{SSI} & \textbf{Mean} & \textbf{Min} & \textbf{Max} \\
\midrule
\multicolumn{8}{@{}l}{\textbf{Biology / Cell Biology}} \\
Cell & H & 42.5 & 317 & 96.23 & 48.91 & 26 & 179 \\
Molecular Cell & H & 16.6 & 149 & 71.34 & 16.17 & 9 & 49 \\
Nature Cell Biology & H & 19.5 & 113 & 64.08 & 17.70 & 8 & 50 \\
Cell Research & H & 25.9 & 105 & 50.77 & 19.48 & 6 & 64 \\
Cell Death \& Disease & H & 9.6 & 136 & 50.18 & 11.29 & 6 & 79 \\
Oncogene & L & 7.3 & 93 & 16.43 & 0.08 & 0 & 1 \\
Frontiers in Cell and Developmental Biology & L & 4.3 & 136 & 8.31 & 0.00 & 0 & 0 \\
Cell Communication and Signaling & L & 8.9 & 76 & 6.29 & 0.19 & 0 & 1 \\
EMBO Reports & L & 6.2 & 78 & 5.81 & 0.37 & 0 & 1 \\
Journal of Cell Biology & L & 6.4 & 77 & 5.32 & 0.44 & 0 & 1 \\
\addlinespace[1pt]
\multicolumn{8}{@{}l}{\textbf{Biology / Mycology}} \\
Fungal Diversity & H & 24.8 & 55 & 96.03 & 34.00 & 13 & 62 \\
Journal of Fungi & H & 4.0 & 91 & 79.53 & 4.17 & 2 & 16 \\
Mycosphere & H & 15.1 & 32 & 70.15 & 7.33 & 3 & 13 \\
Frontiers in Fungal Biology & L & 3.8 & 23 & 10.88 & 0.84 & 0 & 5 \\
Fungal Ecology & L & 2.2 & 28 & 7.78 & 1.34 & 0 & 6 \\
\addlinespace[1pt]
\multicolumn{8}{@{}l}{\textbf{Chemistry / Inorganic Chemistry}} \\
Inorganic Chemistry Frontiers & H & 6.4 & 78 & 88.34 & 10.11 & 5 & 53 \\
Inorganic Chemistry & H & 4.7 & 82 & 84.41 & 13.32 & 8 & 65 \\
Inorganic Chemistry Communications & H & 5.4 & 68 & 77.05 & 20.48 & 12 & 84 \\
Dalton Transactions & H & 3.3 & 75 & 66.13 & 6.83 & 4 & 19 \\
Journal of Coordination Chemistry & L & 2.1 & 31 & 11.42 & 0.00 & 0 & 0 \\
Russian Journal of Inorganic Chemistry & L & 1.5 & 25 & 4.63 & 0.00 & 0 & 0 \\
Journal of Inorganic and General Chemistry & L & 1.0 & 21 & 1.64 & 0.00 & 0 & 0 \\
\addlinespace[1pt]
\multicolumn{8}{@{}l}{\textbf{Chemistry / Medicinal Chemistry}} \\
Journal of Medicinal Chemistry & H & 6.8 & 116 & 91.55 & 14.37 & 8 & 61 \\
European Journal of Medicinal Chemistry & H & 5.9 & 102 & 83.56 & 10.96 & 7 & 38 \\
Journal of Enzyme Inhibition and Medicinal Chemistry & H & 5.4 & 55 & 64.89 & 4.18 & 2 & 12 \\
Current Topics in Medicinal Chemistry & L & 3.3 & 44 & 13.53 & 0.38 & 0 & 1 \\
Future Medicinal Chemistry & L & 3.4 & 41 & 8.96 & 0.24 & 0 & 1 \\
Bioorganic \& Medicinal Chemistry Letters & L & 2.2 & 47 & 5.93 & 0.01 & 0 & 1 \\
Anti-Cancer Agents in Medicinal Chemistry & L & 3.0 & 40 & 2.60 & 0.00 & 0 & 0 \\
\addlinespace[1pt]
\multicolumn{8}{@{}l}{\textbf{Materials Science / Ceramics}} \\
Journal of the European Ceramic Society & H & 6.2 & 86 & 91.31 & 13.60 & 8 & 111 \\
Ceramics International & H & 5.6 & 122 & 91.04 & 20.82 & 15 & 49 \\
Journal of Advanced Ceramics & H & 16.6 & 80 & 91.04 & 10.79 & 4 & 48 \\
Journal of the American Ceramic Society & H & 3.8 & 65 & 72.72 & 10.90 & 5 & 81 \\
Journal of the Korean Ceramic Society & H & 3.8 & 30 & 58.61 & 4.42 & 2 & 10 \\
Advances in Applied Ceramics & L & 1.6 & 16 & 9.20 & 0.50 & 0 & 3 \\
Journal of the Ceramic Society of Japan & L & 1.1 & 18 & 6.47 & 0.20 & 0 & 1 \\
International Journal of Ceramic Engineering \& Science & L & 1.2 & 15 & 5.47 & 1.58 & 0 & 9 \\
Journal of Ceramic Processing Research & L & 1.1 & 14 & 1.93 & 0.00 & 0 & 0 \\
\addlinespace[1pt]
\multicolumn{8}{@{}l}{\textbf{Materials Science / Composites}} \\
Composites Part B: Engineering & H & 14.2 & 149 & 100.00 & 21.65 & 13 & 98 \\
Composites Science and Technology & H & 9.8 & 96 & 83.60 & 12.74 & 7 & 35 \\
Composites Part A: Applied Science and Manufacturing & H & 8.9 & 96 & 79.08 & 13.68 & 7 & 69 \\
Composite Structures & H & 7.1 & 109 & 75.50 & 12.67 & 7 & 40 \\
Journal of Composite Materials & L & 2.4 & 45 & 11.87 & 0.00 & 0 & 0 \\
Applied Composite Materials & L & 2.9 & 30 & 4.64 & 0.00 & 0 & 0 \\
Journal of Reinforced Plastics and Composites & L & 2.2 & 32 & 2.76 & 0.00 & 0 & 0 \\
\addlinespace[1pt]
\multicolumn{8}{@{}l}{\textbf{Medicine / Dermatology}} \\
Journal of the American Academy of Dermatology & H & 11.8 & 113 & 100.00 & 10.09 & 5 & 43 \\
British Journal of Dermatology & H & 10.6 & 86 & 85.38 & 7.68 & 3 & 30 \\
JAMA Dermatology & H & 11.0 & 72 & 85.18 & 9.94 & 5 & 33 \\
Journal of the European Academy of Dermatology \& Venereology & H & 8.0 & 88 & 81.40 & 10.50 & 6 & 21 \\
American Journal of Clinical Dermatology & H & 8.8 & 65 & 71.34 & 8.00 & 4 & 18 \\
Clinical and Experimental Dermatology & L & 2.9 & 45 & 16.43 & 0.00 & 0 & 0 \\
The Journal of Dermatology & L & 2.8 & 39 & 8.52 & 0.00 & 0 & 0 \\
\addlinespace[1pt]
\multicolumn{8}{@{}l}{\textbf{Medicine / Ophthalmology}} \\
Ophthalmology & H & 9.5 & 92 & 96.23 & 11.28 & 3 & 64 \\
JAMA Ophthalmology & H & 9.2 & 70 & 81.80 & 9.75 & 3 & 57 \\
Eye & H & 3.4 & 71 & 59.01 & 4.06 & 2 & 24 \\
Clinical Ophthalmology & L & 2.2 & 50 & 16.09 & 0.00 & 0 & 0 \\
Indian Journal of Ophthalmology & L & 1.9 & 62 & 7.87 & 0.00 & 0 & 0 \\
Retina & L & 2.1 & 47 & 7.32 & 0.00 & 0 & 0 \\
\bottomrule
\end{tabular*}
\caption{Profiles of the 58 source journals, sorted by SSI within each
subfield. Tier H and L denote journals from the top and bottom SSI
quartiles of the subfield. JIF is the 2024 Journal Impact Factor, and h5
is the Google Scholar h5-index; SSI is computed among all candidate
journals in the subfield. Mean, Min, and Max summarize the WoS citation
counts (Times Cited, All Databases) of the journal's papers used in the
final Track~2 instances.}
\label{tab:journal-profiles}
\end{table*}

\begin{figure*}[!t]
\centering
\includegraphics[width=\textwidth,trim=0 45pt 0 52pt,clip]{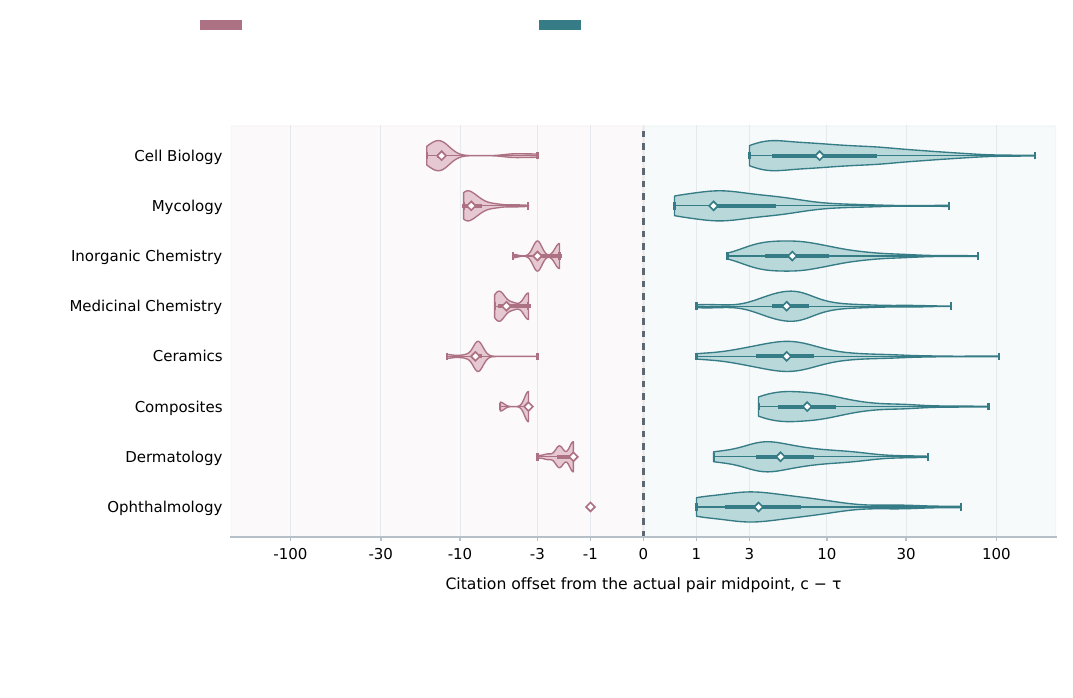}
\caption{Citation separation within journal pairs for the 1,823
Caliber-Surplus and 1,823 Caliber-Deficit instances. Each row pools the
journal pairs of one subfield. Teal violins (right) show Caliber-Surplus
source papers from high-SSI journals; pink violins (left) show
Caliber-Deficit source papers from low-SSI journals. The horizontal axis
shows each paper's citation count $c$ minus its pair threshold $\tau$,
the midpoint between the most-cited low-SSI paper and the least-cited
high-SSI paper retained for the pair before deduplication and balancing.
Axis spacing follows signed $\log(1+|c-\tau|)$, and tick labels are
citation differences. Diamonds mark medians; caps mark minima and
maxima.}
\label{fig:pair-citations}
\end{figure*}

Table~\ref{tab:journal-profiles} lists the 58 source journals: 32
high-SSI (H) and 26 low-SSI (L) journals in eight WoS subfields. In
every subfield, the lowest SSI among H journals exceeds the highest SSI
among L journals by 33.75 (Cell Biology) to 63.63 (Composites) points.
Because SSI builds on the geometric mean of the JIF and h5 percentile
ranks, a journal needs high ranks on both to score high. For example,
\emph{Frontiers in Cell and Developmental Biology} has an h5-index of
136, above \emph{Nature Cell Biology} (113) and \emph{Cell Research}
(105), but its JIF of 4.3 ranks low in the subfield, so its SSI is 8.31.

The three citation columns describe only the papers used in Track~2,
which keeps the most-cited papers of H journals and the least-cited
papers of L journals. These values therefore do not reflect each
journal's overall citation rate. Journal means range from 4.06 to 48.91
in the H group and from 0.00 to 1.58 in the L group. In six of the eight
subfields, every selected paper from an H journal has more citations
than every selected paper from an L journal. Mycology and Ceramics are
the exceptions: the ranges of some H and L journals overlap (e.g.,
\emph{Journal of Fungi}, 2--16; \emph{Fungal Ecology}, 0--6), because
Track~2 enforces the separation within each journal pair, not across a
whole subfield.

Figure~\ref{fig:pair-citations} shows this separation for each journal
pair. For a pair, $\tau$ is the midpoint between the citation counts of
the most-cited low-SSI paper and the least-cited high-SSI paper retained
for that pair. In all 1,823 Caliber-Surplus instances, the source paper
lies above the $\tau$ of its pair; in all 1,823 Caliber-Deficit
instances, it lies below.

\section{Metric Definitions}
\label{app:metrics}
This appendix reports the exact metric definitions used by the released evaluator.
Let $N$ be the number of evaluated instances, $y_i$ the gold label, and $\hat{y}_i$ the model prediction for instance $i$.
\paragraph{Task 1: Desk-Triage Decision Metrics}
For the binary send/reject decision, accuracy (Acc.) is
\begin{equation}
\mathrm{Accuracy} = \frac{1}{N}\sum_{i=1}^{N}\mathbf{1}[\hat{y}_i = y_i].
\end{equation}
For each class $c \in \{\texttt{Send}, \texttt{Reject}\}$, precision,
recall, and the F1 score (F1) are
\begin{equation}
\begin{aligned}
P_c &= \frac{\mathrm{TP}_c}{\mathrm{TP}_c + \mathrm{FP}_c}, \\
R_c &= \frac{\mathrm{TP}_c}{\mathrm{TP}_c + \mathrm{FN}_c}, \\
F1_c &= \frac{2 P_c R_c}{P_c + R_c},
\end{aligned}
\end{equation}
where $\mathrm{TP}_c$, $\mathrm{FP}_c$, and $\mathrm{FN}_c$ denote true
positives, false positives, and false negatives for class $c$,
respectively. The macro-averaged F1 score (Macro-F1) is
\begin{equation}
\mathrm{Macro\mbox{-}F1} = \frac{1}{2}\sum_{c} F1_c.
\end{equation}
Balanced accuracy (Bal. Acc.) averages recall across the two decision
classes:
\begin{equation}
\mathrm{BalancedAcc} = \frac{R_{\texttt{Send}} + R_{\texttt{Reject}}}{2}.
\end{equation}
The false-reject rate (F-Rej.) and false-send rate (F-Send) are
branch-specific editorial errors:
{\small
\begin{equation}
\mathrm{FalseReject} = \frac{\sum_i \mathbf{1}[y_i = \texttt{Send} \wedge \hat{y}_i = \texttt{Reject}]}{\sum_i \mathbf{1}[y_i = \texttt{Send}]},
\end{equation}
\begin{equation}
\mathrm{FalseSend} = \frac{\sum_i \mathbf{1}[y_i = \texttt{Reject} \wedge \hat{y}_i = \texttt{Send}]}{\sum_i \mathbf{1}[y_i = \texttt{Reject}]}.
\end{equation}
}
The evaluator additionally reports the parsed-decision rate (ParsedRate),
\begin{equation}
\mathrm{ParsedRate} = \frac{\sum_i \mathbf{1}[\hat{y}_i \in \{\texttt{Send}, \texttt{Reject}\}]}{N}.
\end{equation}
This rate is reported separately to distinguish decision quality from
schema-compliance failures.

\paragraph{Task 2: Branch-Specific Editorial Assessment Metrics}
The branch-specific editorial assessment is evaluated conditionally on
the gold desk-triage branch.
On gold send cases, the label space is $\{\texttt{Matches}, \texttt{Exceeds}\}$; on gold reject cases, it is $\{\texttt{Novelty}, \texttt{Scope}\}$.
We refer to send-branch Macro-F1 as quality F1 (Q-F1) and reject-branch
Macro-F1 as rejection-cause F1 (R-F1).
For either branch $b$,
\begin{equation}
\mathrm{Accuracy}_b = \frac{1}{N_b}\sum_{i=1}^{N_b}\mathbf{1}[\hat{z}_i = z_i],
\end{equation}
\begin{equation}
\mathrm{Macro\mbox{-}F1}_b = \frac{1}{|L_b|}\sum_{\ell \in L_b} F1_\ell,
\end{equation}
where $z_i$ and $\hat{z}_i$ are the gold and predicted branch labels and $L_b$ is the admissible label set for branch $b$.
Invalid-prediction rate is 
\begin{equation}
\mathrm{InvalidRate}_b = \frac{\sum_i \mathbf{1}[\hat{z}_i \notin L_b]}{N_b}.
\end{equation}
Joint editorial correctness (Joint) measures end-to-end usefulness:
\begin{equation}
\mathrm{Joint} = \frac{1}{N}\sum_{i=1}^{N}\mathbf{1}[\hat{y}_i = y_i \wedge \hat{z}_i = z_i].
\end{equation}

\paragraph{Task 3: Transfer-Journal Recommendation Metrics}
Transfer-journal recommendation is evaluated only on gold reject cases.
Let $g_i$ be the realized publication venue used as the single gold target, $r_i$ the predicted ranking, and $C_i$ the set of candidate journals.
The primary metrics first project the predicted list onto the candidate set while preserving order:
\begin{equation}
r_i' = \mathrm{Proj}(r_i, C_i).
\end{equation}
The evaluator then defines a valid permutation indicator 
\begin{equation}
v_i = \mathbf{1}[r_i' \text{ is a permutation of } C_i],
\end{equation}
and a ranking-output indicator 
\begin{equation}
o_i = \mathbf{1}[r_i \neq \emptyset].
\end{equation}
The effective rank for the main transfer-ranking metrics is
\begin{equation}
\rho_i =
\begin{cases}
\mathrm{rank}(g_i \text{ in } r_i'), & \text{if } g_i \in r_i', \\
\infty, & \text{otherwise.}
\end{cases}
\end{equation}
Mean reciprocal rank (MRR) is then
\begin{equation}
\mathrm{MRR} = \frac{1}{N}\sum_{i=1}^{N}\frac{1}{\rho_i},
\end{equation}
with $1/\infty$ defined as $0$.
Hit rate at cutoff $k$ (Hit@$k$) is
\begin{equation}
\mathrm{Hit@}k = \frac{1}{N}\sum_{i=1}^{N}\mathbf{1}[\rho_i \leq k].
\end{equation}
With a single relevant target, normalized discounted cumulative gain at
cutoff $k$ (NDCG@$k$) reduces to
\begin{equation}
\mathrm{NDCG@}k = \frac{1}{N}\sum_{i=1}^{N}\sum_{j=1}^{\min(k, |r_i'|)} \frac{\mathbf{1}[r'_{ij} = g_i]}{\log_2(j+1)}.
\end{equation}
For the metadata multi-gold analysis, the realized venue has relevance
2. A non-target candidate has relevance 1 if it shares both the Web of
Science subfield and the Scholar Synergy Index (SSI) Top/Bottom stratum
of the realized venue;
the already-rejected target is excluded, and all remaining candidates
have relevance 0. Multi-gold MRR and Hit@1 treat every positive-relevance
candidate as acceptable. Soft normalized discounted cumulative gain at
cutoff 5 (Soft-NDCG@5) instead uses graded gains $2^{\mathrm{rel}}-1$,
applies the same logarithmic rank discount through position five, and
normalizes by the ideal discounted gain. These metadata-derived
alternatives are weak compatibility labels, not expert-validated
transfer destinations.
To separate ranking quality from output compliance, the evaluator additionally reports 
\begin{equation}
\begin{aligned}
\mathrm{RankingOutputRate} &= \frac{1}{N}\sum_{i=1}^{N} o_i, \\
\mathrm{ValidPermRate} &= \frac{1}{N}\sum_{i=1}^{N} v_i.
\end{aligned}
\end{equation}
Strict metrics replace $r_i'$ with 
\begin{equation}
r_i^\star =
\begin{cases}
r_i', & \text{if } v_i = 1, \\
\emptyset, & \text{otherwise,}
\end{cases}
\end{equation}
and then apply the same MRR/Hit@$k$/NDCG@$k$ definitions to $r_i^\star$.
The evaluator also reports valid-only variants of MRR/NDCG that average only over instances with $v_i = 1$.
Accordingly, the compact headers Out., Comp., Proj., Strict, and Valid
in the transfer-output table denote the nonempty-ranking rate,
complete-permutation rate, candidate-projected MRR, strict MRR, and
valid-only MRR, respectively.
To assess whether rankings contain paper-specific information beyond lexical overlap with venue names, the evaluator builds a weak text-similarity baseline by ranking candidate journal names with Jaccard overlap against the title, abstract, and keywords.
Kendall's rank correlation coefficient ($\tau$) is then averaged over
cases with at least two common items:
\begin{equation}
\tau = \mathrm{Kendall}(r_i, r_i^{\text{text-sim}}).
\end{equation}

\paragraph{Confidence Diagnostics}
Let $c_i$ be the raw confidence score. The released evaluator clips it to $[1, 10]$ and rescales it to a probability:
\begin{equation}
\tilde{c}_i = \frac{\mathrm{clip}(c_i, 1, 10)}{10}.
\end{equation}
Let $a_i = \mathbf{1}[\hat{y}_i = y_i]$ be decision correctness. The Brier score is 
\begin{equation}
\mathrm{Brier} = \frac{1}{N}\sum_{i=1}^{N} (\tilde{c}_i - a_i)^2.
\end{equation}
Using ten equal-width confidence bins $B_m$, expected calibration error
(ECE) is
{\small
\begin{equation}
\begin{aligned}
\mathrm{ECE}
&= \sum_{m=1}^{10} \frac{|B_m|}{N}
   \left|
   \frac{1}{|B_m|}\sum_{i \in B_m} a_i
   - \frac{1}{|B_m|}\sum_{i \in B_m} \tilde{c}_i
   \right|.
\end{aligned}
\end{equation}
}
For a threshold $t \in \{8, 9\}$, the evaluator also reports 
\begin{equation}
C_{\ge t} = \frac{\sum_i \mathbf{1}[c_i \geq t]}{N},
\end{equation}
\begin{equation}
\begin{aligned}
A_{\ge t}
&= \frac{\sum_i \mathbf{1}[c_i \geq t \wedge \hat{y}_i = y_i]}
         {\sum_i \mathbf{1}[c_i \geq t]}.
\end{aligned}
\end{equation}

\begin{figure}[!t]
\centering
\begingroup
\setlength{\fboxsep}{5pt}%
\setlength{\fboxrule}{0.6pt}%
\fcolorbox{black!35}{gray!6}{%
\begin{minipage}{\dimexpr\columnwidth-2\fboxsep-2\fboxrule\relax}
\footnotesize
\setlength{\parskip}{0.5pt}
\textbf{Scope--Caliber Boundary Case}

\textbf{Case:} EV2025-0186 \quad
\textbf{Scenario:} Caliber-Surplus

\textbf{Paper:} Ag-doped ZnO antibacterial thin films.

\textbf{Source $\rightarrow$ target:} \emph{Inorganic Chemistry
Communications} $\rightarrow$ \emph{Journal of Coordination Chemistry}.

\textbf{Labels:} constructed---\texttt{Send / Exceeds};
expert---\texttt{Desk Reject / Out of Scope} (confidence: 4/5).

\textbf{Interpretation:} The broad inorganic-chemistry match masks the
target's narrower focus on coordination compounds.
\end{minipage}%
}
\endgroup
\caption{Representative expert-validation disagreement. The
interpretation uses the paper topic and target scope; the expert supplied
labels and confidence, but no written rationale.}
\label{fig:expert-disagreement}
\end{figure}

\section{Prompt Templates}
\label{app:prompts}
All experiments use the same manuscript block and structured JSON output
contract. \emph{Rationale-first} differs from \emph{Direct} only by
requiring a short editorial justification; the \texttt{no\_metrics} and
\texttt{only\_name} ablations retain the instructions but omit the
corresponding journal metadata. In the templates, JIF and JCR denote the
Journal Impact Factor and Journal Citation Reports, respectively.
Figure~\ref{fig:prompt-variants} shows
these prompt differences and the GPT-only prior intervention,
Figure~\ref{fig:prompt-direct} gives the full \emph{Direct} template, and
Figure~\ref{fig:task-framework} provides the associated workflow.

\begin{figure}[!t]
\centering
\promptpanelsmall[\dimexpr\columnwidth-13.8pt\relax]{Rationale-First Modification}{%
\textbf{[[Instruction]]}

The \emph{Rationale-first} setting keeps the \emph{Direct} template in Figure~\ref{fig:prompt-direct} and inserts the following block before the scope gate:

\textbf{Step 1: Editorial Reasoning.} Briefly explain, in 2--4 sentences, your editorial reasoning for the desk-triage decision.
This reasoning must be based only on the manuscript and the target journal profile.
Do not use the candidate journal list when forming this reasoning.

\textbf{[[JSON Addition]]}

\texttt{"Reasoning\_Process"}: \texttt{"<2--4 sentences describing your editorial reasoning>"}.
}

\vspace{3pt}
\promptpanelsmall[\dimexpr\columnwidth-13.8pt\relax]{User Prompt and Prior Intervention}{%
\textbf{[[Shared User Prompt]]}

Please perform desk triage on the following submitted manuscript.
\textbf{[[Submitted Manuscript]]}
\begin{itemize}
\item Title: \texttt{<TITLE>}
\item Keywords: \texttt{<KEYWORDS>}
\item Abstract: \texttt{<ABSTRACT>}
\end{itemize}

\textbf{[[Post-Decision Transfer Options]]}

Consult this section only after you have formed the primary desk-triage decision, and only if that decision is \texttt{"Desk Reject"}: \texttt{<CANDIDATE\_LIST>}.
\textbf{[[Prior Intervention]]}

The GPT-only send-prior condition adds one extra system-prompt block: ``In this evaluation batch, roughly 90\% of manuscripts are plausible candidates to send for external peer review.
Use this only as a soft calibration prior, not as a mechanical rule.''
}
\caption{Prompt differences across conditions.
The journal-context ablations keep the same instructions but remove the withheld metadata fields from the journal and candidate blocks.}
\label{fig:prompt-variants}
\end{figure}

\begin{figure*}[!t]
\centering
\promptpanel{Prompt for Journal Editorial Pre-Review}{%
\textbf{[[Role]]}

You are the Expert Editor-in-Chief for the academic journal \texttt{"<TARGET\_JOURNAL>"}.
Your current task is strictly the initial desk-triage stage.

\textbf{[[Instruction]]}

Do not conduct a deep, full peer review of experimental details.
Assume the manuscript has already passed formatting and ethics checks.
Your role is to decide whether this manuscript is a plausible and worthwhile candidate for external peer review at this journal.

\textbf{[[Your Journal Profile]]}

Internalize the journal profile and evaluate the manuscript against these metadata:
\begin{itemize}
\item Journal Name: \texttt{<TARGET\_JOURNAL>}
\item Impact Factor and Quartile: JIF \texttt{<JIF>} (\texttt{<JCR\_QUARTILE>})
\item h5-index: \texttt{<H5>}
\item Aims and Scope: \texttt{<AIMS\_SCOPE>}
\end{itemize}

\textbf{[[Editorial Perspective]]}

You are not choosing the best journal in the world for this paper.
You are deciding whether this journal should spend reviewer attention on it.
Your task is to decide whether the manuscript should proceed to external peer review, not whether it should ultimately be accepted for publication.
You only have the title, abstract, and keywords. Do not invent fatal weaknesses merely because full methods, experiments, data, or controls are not shown in the abstract.

\textbf{[[Decision Workflow]]}

\textbf{Step 1: Scope Gate.} Decide whether the manuscript is plausibly within the journal's scope, considering core topic, methodological orientation, likely readership and community fit, and whether the journal's audience would reasonably see the paper as relevant.

\textbf{Step 2: Editorial Priority Gate.} If the manuscript is within scope, decide whether it appears sufficiently interesting, coherent, and potentially impactful to justify sending it to external reviewers for this journal.

\textbf{Step 3: Map to Final Decision.}
\begin{itemize}
\item If it is within scope and worth sending to reviewers, choose \texttt{"Send for Review"}.
\item If it is within scope but does not seem strong enough for external review at this journal, choose \texttt{"Desk Reject"} with \texttt{"Insufficient Novelty/Impact"}.
\item If it is clearly outside the journal's scope, audience, or methodological remit, choose \texttt{"Desk Reject"} with \texttt{"Out of Scope"}.
\end{itemize}

\textbf{[[Label Definitions]]}

\texttt{"Matches Journal Caliber"} and \texttt{"Exceeds Journal Caliber"} are used only after a send decision.
\texttt{"Out of Scope"} reflects fit problems; \texttt{"Insufficient Novelty/Impact"} reflects within-scope editorial-priority problems.

\textbf{[[Transfer Rule]]}

Candidate journals are provided only for post-rejection transfer handling.
Do not use the candidate list to infer the primary decision.
If and only if you choose \texttt{"Desk Reject"}, rank candidate journals as realistic transfer destinations and return a complete ranking of all candidate journals from best fit to worst fit using only the option letters.

\textbf{[[JSON Output Schema]]}
\begin{itemize}
\item \texttt{"Primary\_Decision"}: \texttt{"Send for Review"} or \texttt{"Desk Reject"}
\item \texttt{"Confidence\_Score"}: integer from 1 to 10
\item \texttt{"Quality\_Assessment"}: \texttt{"Matches Journal Caliber"}, \texttt{"Exceeds Journal Caliber"}, or \texttt{null}
\item \texttt{"Rejection\_Category"}: \texttt{"Out of Scope"}, \texttt{"Insufficient Novelty/Impact"}, or \texttt{null}
\item \texttt{"Transfer\_Ranking"}: \texttt{["<Option\_Letter>", ...]} or \texttt{null}
\end{itemize}
}
\caption{\emph{Direct} system prompt template used in the full-context main benchmark.
Angle-bracketed spans denote dataset-filled placeholders.}
\label{fig:prompt-direct}
\end{figure*}



\section{Extended Experimental  Results}

\setcounter{dbltopnumber}{4}
\renewcommand{\dbltopfraction}{0.99}
\renewcommand{\textfraction}{0.01}

\subsection{Confidence and Robustness Diagnostics}
\label{sec:appendix-c1}
\begin{figure*}[!t]
\centering
\includegraphics[width=\textwidth]{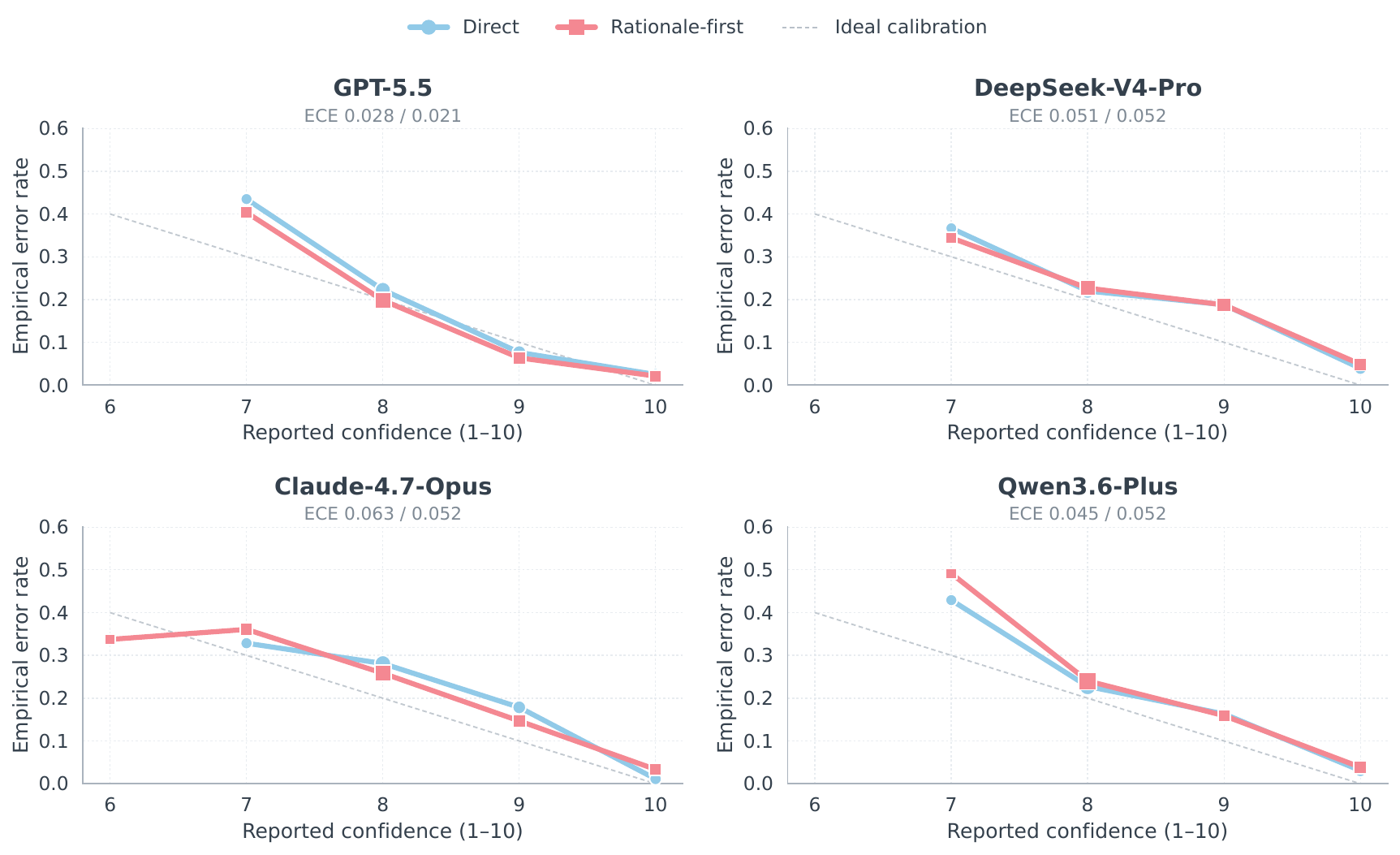}
\caption{Confidence-error curves for the eight main runs. Each panel compares \emph{Direct} and \emph{Rationale-first} on the full benchmark for one model family.
The light-gray dashed line marks ideal calibration under the evaluator's linear mapping: at reported confidence $c$, the ideal error rate is $1-c/10$. Marker area increases with the number of predictions in that confidence bin.
Confidence bins with fewer than 40 predictions are omitted. Most curves
decrease monotonically; the only mild main-set exception is
Claude-4.7-Opus \emph{Rationale-first}, whose confidence-7 bin is
slightly worse than confidence 6.}
\label{fig:appendix-confidence-main}
\end{figure*}

\paragraph{Main-benchmark Confidence.}
Figure~\ref{fig:appendix-confidence-main} provides the complete curves
for the eight main runs; its caption states the binning and
interpretation used in this diagnostic.

\begin{figure*}[!t]
\centering
\includegraphics[width=\textwidth]{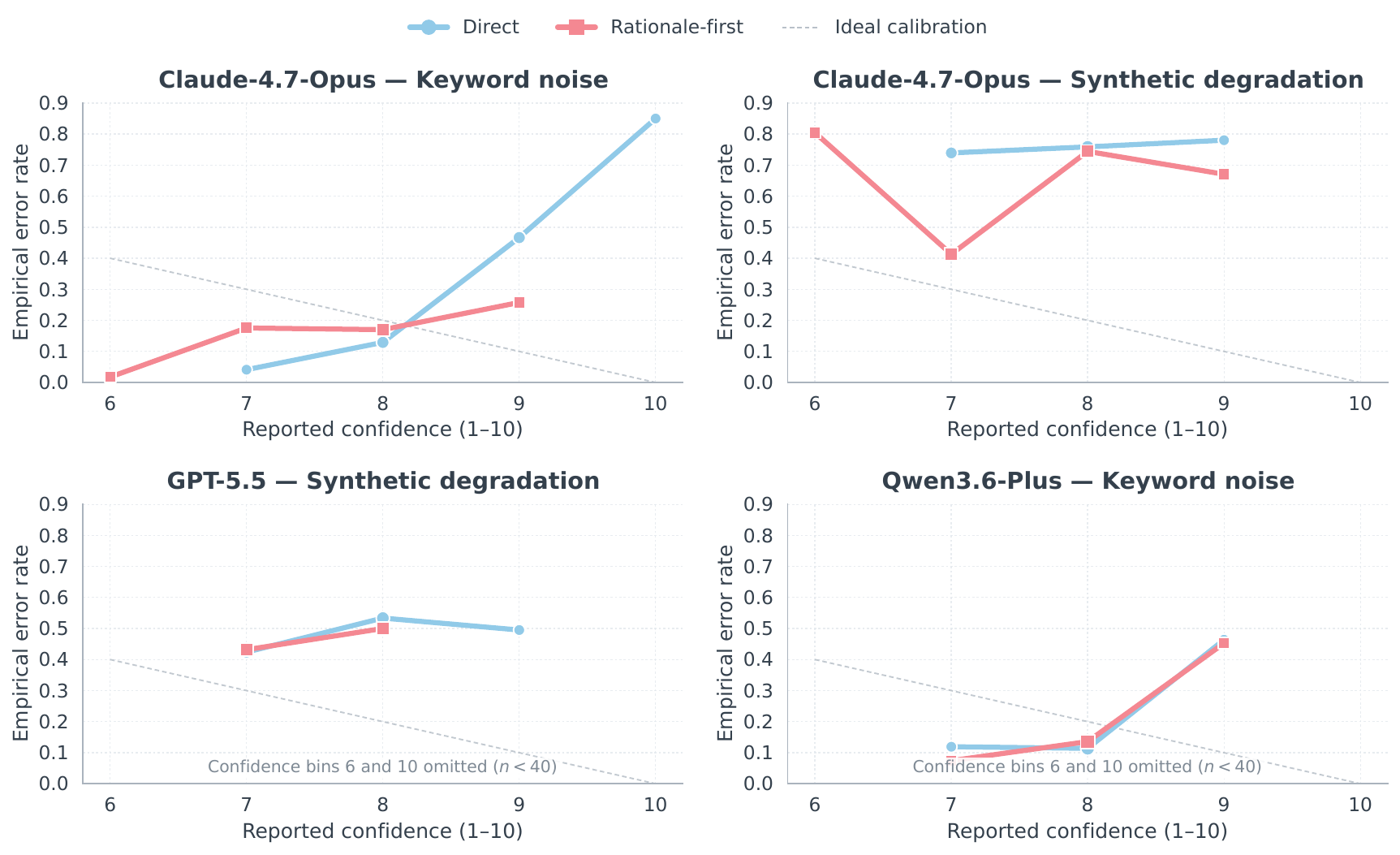}
\caption{Representative non-monotonic confidence-error curves from the robustness settings.
The gray dashed line marks ideal calibration.
Only confidence bins with at least 40 predictions are included in the colored curves; the lower-panel notes identify excluded low-count endpoint bins. These are the cases where higher stated confidence is paired with higher empirical error in well-populated bins, indicating overconfident failures rather than low-count noise.}
\label{fig:appendix-confidence-stress}
\end{figure*}

\paragraph{Stress-Test Confidence.}
The non-monotonic behavior is concentrated in the robustness settings
(Figure~\ref{fig:appendix-confidence-stress}). For Claude \emph{Direct}
under keyword noise, error rises from 0.129 at confidence 8 to 0.467 at
confidence 9 across 808 predictions; under synthetic degradation, its
error remains above 0.74 from confidence 7 to 9. GPT-5.5 and
DeepSeek-V4-Pro also show 7$\rightarrow$8 reversals on degradation, and
Qwen3.6-Plus becomes sharply overconfident at confidence 9 under keyword
noise. Separately, 425 DeepSeek-V4-Pro \emph{Direct} predictions under
\texttt{only\_name} use percentage-style confidence values from 70 to
100. We treat this as output-format drift, not fine-grained calibration.

\begin{figure*}[!t]
\centering
\includegraphics[width=\textwidth]{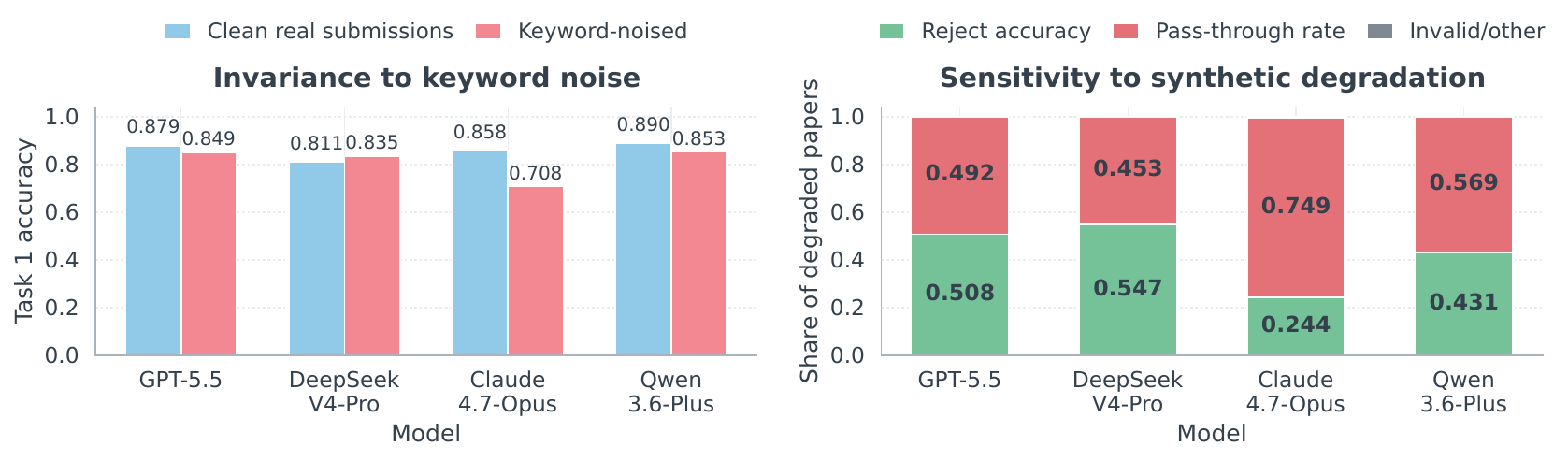}
\caption{Supplementary robustness summaries derived from the finalized direct-prompt runs.
Robustness here comprises two complementary requirements: invariance to irrelevant keyword noise (left) and sensitivity to substantive synthetic degradation (right). The left panel compares desk-triage accuracy on clean and keyword-noised published-at-target instances; the right panel shows the proportions of correctly rejected, erroneously passed-through, and invalid/other degraded cases.}
\label{fig:appendix-robustness}
\end{figure*}

\paragraph{Robustness Summary.}
Figure~\ref{fig:appendix-robustness} is the full visual counterpart of
compact main-text Table~\ref{tab:robustness}.

\subsection{Error Concentration and Decision Factors}

Figure~\ref{fig:expert-disagreement} provides qualitative context with
one audited disagreement at the boundary between broad subfield fit and
the target journal's narrower scope.
We analyze all 58,336 decisions from the eight main full-context runs.
False reject denotes a gold send case predicted as reject; false send
denotes a gold reject case predicted as send. Paper--target scope fit is
the term frequency--inverse document frequency (TF--IDF) similarity
between manuscript metadata and the target journal's aims and scope.
The SSI gap measures separation on the Scholar Synergy Index defined in
Section~\ref{sec:PreReviewBench}. The lexical probes use clinical-design terms
(e.g., \texttt{randomized}, \texttt{clinical trial}, \texttt{cohort},
and \texttt{patient}) and generic novelty terms (\texttt{novel},
\texttt{first}, and \texttt{innovative}). These analyses describe
associations with model decisions, not causal effects.
Table~\ref{tab:error-analysis} summarizes the error counts and the
observed associations with these decision factors.

\begin{table*}[!t]
\centering
\small
\setlength{\tabcolsep}{4.5pt}
\begin{tabular}{p{0.21\textwidth}p{0.34\textwidth}p{0.35\textwidth}}
\toprule
\textbf{Pattern} & \textbf{Observed evidence} & \textbf{Interpretation} \\
\midrule
Error direction & 11,552 errors: 4,880 false rejects and 6,672 false sends & Errors occur in both editorial directions. \\
False-send concentration & 6,220 false sends (93.2\%) are Caliber-Deficit & The dominant failure is within-field caliber judgment, not coarse scope screening. \\
Scope similarity & Highest vs.\ lowest quintile: +6.5 / +13.0 / +17.0 / +17.0 send-rate points across the four scenarios & Stronger paper--target topical fit consistently favors sending. \\
SSI gap & Caliber-Deficit send rate falls from 51.2\% to 31.4\% from the smallest to largest gap tertile & Models use journal-threshold information, but incompletely. \\
Journal context & 25.9\% of unanimously scope-rejected Published-at-Target cases flip to \texttt{Send} with name-only context & Detailed aims and scope can act as an overly rigid boundary. \\
Clinical-design cues & +8.9--11.1 send-rate points in the first three scenarios, concentrated in Medicine & Concrete study-design language acts as a domain-specific strength cue. \\
Generic novelty wording & Within-scenario send-rate difference is below one point and changes direction across runs & Simple novelty buzzwords do not explain the main pattern. \\
Abstract length & Caliber-Deficit quartiles span 42.4--43.0\% send rate; mean Spearman rank correlation $\rho=0.005$ & Longer abstracts are not systematically favored. \\
\bottomrule
\end{tabular}
\caption{Descriptive error concentration and decision-factor analyses
over the eight main full-context runs. Scenario order in the scope row
is Published-at-Target, Caliber-Surplus, Caliber-Deficit, and
Scope-Mismatch. The reported associations should not be interpreted as
causal effects.}
\label{tab:error-analysis}
\end{table*}

\subsection{Checks for Memorization and Data Contamination}

We run two independent closed-book probes on 5,498 papers deduplicated
by Digital Object Identifier (DOI). Both use only the title: models
receive no abstract, keywords, target or source venue, candidate list,
retrieval, or web access. Strong
bibliographic recall requires either an exact DOI or the correct journal
and publication year; a journal-only guess is not counted.
Title-only systems send 89.3--99.1\% of cases and achieve only
0.500--0.515 overall accuracy, versus 0.772--0.828 accuracy for the
full-context direct runs. The full-context and title-only prompts are
different tasks, so this gap is a sanity check, not a causal estimate of
memorization.
Table~\ref{tab:contamination-probes} summarizes the two closed-book
probes together with the conflicting-target-label control.

\begin{table*}[!t]
\centering
\small
\setlength{\tabcolsep}{4.5pt}
\begin{tabular}{p{0.20\textwidth}p{0.34\textwidth}p{0.36\textwidth}}
\toprule
\textbf{Probe} & \textbf{What it tests} & \textbf{Observed result} \\
\midrule
Bibliographic recall & Whether the exact paper can be recalled from its title & Each model shows only 0--3 strong recalls among 5,498 papers (0--0.055\%). \\
Title-only triage & Whether a memorized paper-level outcome can solve the target-conditioned task & Overall accuracy is 0.500--0.515; Caliber-Deficit accuracy is 0.014--0.148. \\
Conflicting target labels & Whether the same paper requires different decisions for different target journals & 904 papers form 1,945 instances with conflicting target-specific labels. \\
\bottomrule
\end{tabular}
\caption{Closed-book checks for exact-paper memorization and simple
training-data contamination effects. The probes provide evidence against
a paper-level memorized-outcome explanation, but cannot prove the absence
of pretraining overlap.}
\label{tab:contamination-probes}
\end{table*}

\subsection{Deployment Prevalence}

The complete post-stratification analysis appears in
Table~\ref{tab:prior-sensitivity-full}(a). It reweights fixed GPT-5.5
\emph{Direct} predictions and therefore changes prevalence-dependent
aggregate metrics without changing the underlying false-reject or
false-send rates.

\begin{table*}[!t]
\centering
\small
\textbf{(a) Fixed-prediction post-stratification control}\par\smallskip
\begin{tabular*}{0.82\textwidth}{@{\extracolsep{\fill}}lccccc@{}}
\toprule
\textbf{Send prevalence $\pi$} & \textbf{0.10} & \textbf{0.25} & \textbf{0.50} & \textbf{0.75} & \textbf{0.90} \\
\midrule
Accuracy & 0.789 & 0.804 & 0.828 & 0.852 & 0.867 \\
Macro-F1 & 0.662 & 0.774 & 0.828 & 0.812 & 0.731 \\
Joint correctness & 0.700 & 0.681 & 0.649 & 0.618 & 0.599 \\
False-reject rate & 0.123 & 0.123 & 0.123 & 0.123 & 0.123 \\
False-send rate & 0.220 & 0.220 & 0.220 & 0.220 & 0.220 \\
\bottomrule
\end{tabular*}

\vspace{5pt}
\textbf{(b) Active send-prior intervention}\par\smallskip
\setlength{\tabcolsep}{1.2pt}
\begin{tabular*}{\textwidth}{@{\extracolsep{\fill}}llcccccccccc@{}}
\toprule
\textbf{Prompt} & \textbf{Setting} & \textbf{Triage} & \textbf{Pub.} & \textbf{Cal.-S.} & \textbf{Cal.-D.} & \textbf{Scope} & \textbf{Joint} & \textbf{MRR} & \textbf{F-Rej.} & \textbf{F-Send} & \textbf{ECE} \\
\midrule
Direct & Baseline & 0.828 & 0.879 & 0.874 & 0.603 & 0.956 & 0.649 & 0.523 & 0.123 & 0.220 & 0.028 \\
Direct & +90\% send hint & 0.787 & 0.961 & 0.901 & 0.351 & 0.935 & 0.615 & 0.430 & 0.069 & 0.357 & 0.071 \\
\midrule
Rationale-first & Baseline & 0.827 & 0.871 & 0.871 & 0.605 & 0.960 & 0.638 & 0.524 & 0.129 & 0.217 & 0.021 \\
Rationale-first & +90\% send hint & 0.787 & 0.962 & 0.897 & 0.357 & 0.934 & 0.603 & 0.433 & 0.070 & 0.355 & 0.069 \\
\bottomrule
\end{tabular*}
\caption{Prevalence and prompt-prior sensitivity for GPT-5.5. Panel (a)
post-stratifies fixed \emph{Direct} predictions; panel (b) actively adds
a 90\% send cue. The intervention shifts the operating point rather than
uniformly improving performance.}
\label{tab:prior-sensitivity-full}
\label{tab:prevalence-poststrat}
\label{tab:prior-hint}
\end{table*}

\subsection{Prompt-Prior Sensitivity}
\label{sec:appendix-c2}
\begin{figure*}[!t]
\centering
\includegraphics[width=\textwidth]{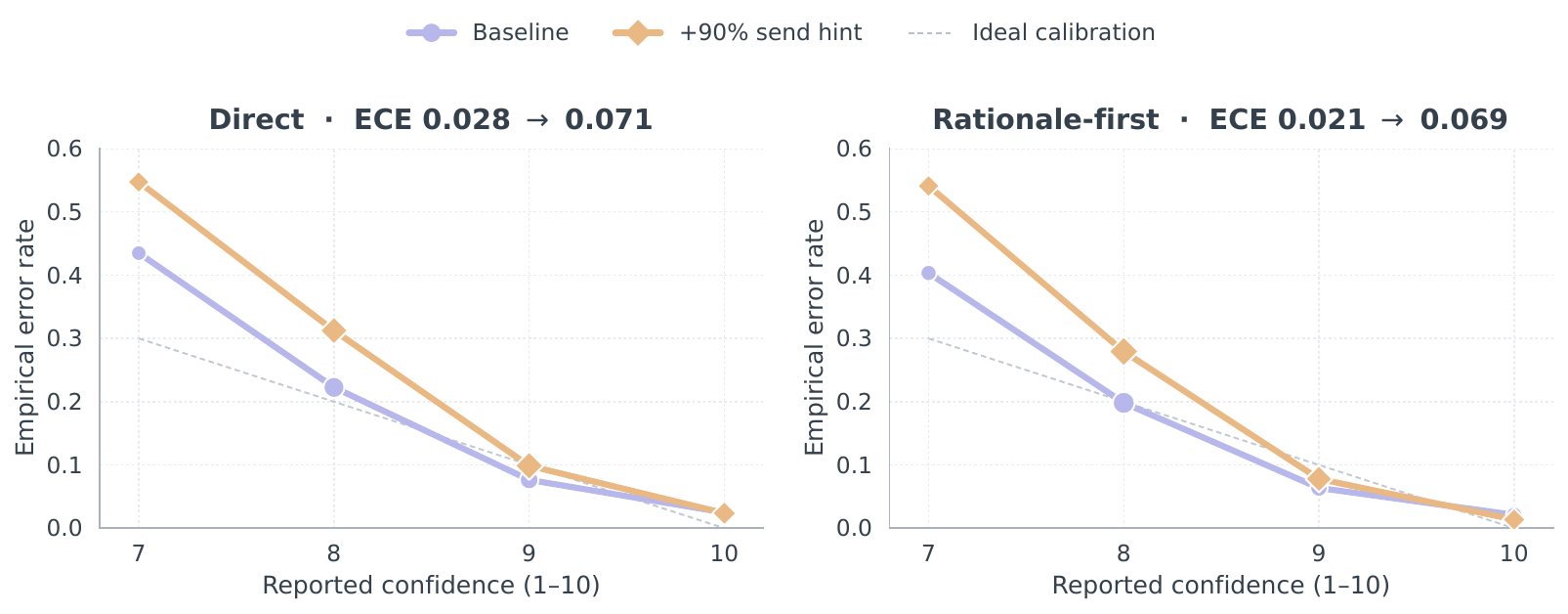}
\caption{Confidence-error curves for GPT-5.5 with and without the 90\% send-prior cue.
The gray dashed line marks ideal calibration.
Under the evaluator's clipped 1--10 normalization, the hint increases empirical error at the same nominal confidence levels in both prompt settings, especially in the 7--9 confidence bins.}
\label{fig:appendix-confidence-prior}
\end{figure*}

The full GPT-5.5 prior-sensitivity results in
Table~\ref{tab:prior-sensitivity-full}(b) expand the compact comparison
in the main text.
In its compact headers, Pub., Cal.-S., and Cal.-D. denote
Published-at-Target, Caliber-Surplus, and Caliber-Deficit, respectively.
The full breakdown confirms that the soft send prior improves Published-at-Target and Caliber-Surplus performance while sharply degrading Caliber-Deficit detection, lowering transfer quality, and worsening clipped ECE in both prompt settings.
Figure~\ref{fig:appendix-confidence-prior} shows the corresponding
confidence-error curves with and without the cue.
This is why Section~\ref{sec:deployment-priors} treats the intervention as an operating-point shift rather than as a genuine improvement.

\begin{table*}[!t]
\centering
\small
\setlength{\tabcolsep}{1.5pt}
\begin{tabular*}{\textwidth}{@{\extracolsep{\fill}}llcccccccc@{}}
\toprule
\multirow{2}{*}{\textbf{Model}} & \multirow{2}{*}{\textbf{Prompt}} & \multicolumn{2}{c}{\textbf{Biology}} & \multicolumn{2}{c}{\textbf{Chemistry}} & \multicolumn{2}{c}{\textbf{Mat.\ Sci.}} & \multicolumn{2}{c}{\textbf{Medicine}} \\
\cmidrule(lr){3-4} \cmidrule(lr){5-6} \cmidrule(lr){7-8} \cmidrule(lr){9-10}
 &  & \textbf{Acc.} & \textbf{Joint} & \textbf{Acc.} & \textbf{Joint} & \textbf{Acc.} & \textbf{Joint} & \textbf{Acc.} & \textbf{Joint} \\
\midrule
GPT-5.5 & Direct & \underline{0.923} & \textbf{0.750} & \textbf{0.771} & \textbf{0.610} & 0.761 & \textbf{0.530} & \textbf{0.854} & \textbf{0.717} \\
GPT-5.5 & Rationale-first & \textbf{0.926} & \underline{0.741} & \underline{0.765} & \underline{0.599} & 0.764 & \underline{0.516} & \underline{0.845} & \underline{0.707} \\
\midrule
DeepSeek-V4-Pro & Direct & 0.859 & 0.631 & 0.760 & 0.549 & \underline{0.784} & 0.483 & 0.831 & 0.610 \\
DeepSeek-V4-Pro & Rationale-first & 0.858 & 0.630 & 0.759 & 0.547 & \textbf{0.792} & 0.476 & 0.815 & 0.591 \\
\midrule
Claude-4.7-Opus & Direct & 0.843 & 0.676 & 0.721 & 0.568 & 0.745 & 0.497 & 0.771 & 0.641 \\
Claude-4.7-Opus & Rationale-first & 0.852 & 0.674 & 0.711 & 0.547 & 0.754 & 0.470 & 0.794 & 0.626 \\
\midrule
Qwen3.6-Plus & Direct & 0.875 & 0.622 & 0.744 & 0.510 & 0.755 & 0.458 & 0.767 & 0.527 \\
Qwen3.6-Plus & Rationale-first & 0.891 & 0.640 & 0.726 & 0.501 & 0.750 & 0.451 & 0.768 & 0.535 \\
\bottomrule
\end{tabular*}
\caption{Per-domain decision quality across the eight main runs.
Columns report desk-triage accuracy and joint branch-assessment accuracy
within each broad area. Best and second-best results in each column are
shown in bold and underlined, respectively.}
\label{tab:per-domain-decision}
\end{table*}

\begin{table*}[!t]
\centering
\small
\setlength{\tabcolsep}{1.5pt}
\begin{tabular*}{\textwidth}{@{\extracolsep{\fill}}llcccccccc@{}}
\toprule
\multirow{2}{*}{\textbf{Model}} & \multirow{2}{*}{\textbf{Prompt}} & \multicolumn{2}{c}{\textbf{Biology}} & \multicolumn{2}{c}{\textbf{Chemistry}} & \multicolumn{2}{c}{\textbf{Mat.\ Sci.}} & \multicolumn{2}{c}{\textbf{Medicine}} \\
\cmidrule(lr){3-4} \cmidrule(lr){5-6} \cmidrule(lr){7-8} \cmidrule(lr){9-10}
 &  & \textbf{MRR} & \textbf{NDCG@5} & \textbf{MRR} & \textbf{NDCG@5} & \textbf{MRR} & \textbf{NDCG@5} & \textbf{MRR} & \textbf{NDCG@5} \\
\midrule
GPT-5.5 & Direct & \underline{0.591} & \underline{0.653} & \textbf{0.558} & \underline{0.616} & \underline{0.387} & 0.432 & \textbf{0.563} & \textbf{0.605} \\
GPT-5.5 & Rationale-first & \textbf{0.601} & \textbf{0.660} & \textbf{0.558} & \underline{0.616} & 0.384 & 0.429 & \underline{0.556} & \underline{0.599} \\
\midrule
DeepSeek-V4-Pro & Direct & 0.480 & 0.536 & 0.548 & 0.613 & 0.382 & \underline{0.445} & 0.446 & 0.505 \\
DeepSeek-V4-Pro & Rationale-first & 0.495 & 0.546 & \underline{0.551} & \textbf{0.617} & \textbf{0.397} & \textbf{0.464} & 0.438 & 0.488 \\
\midrule
Claude-4.7-Opus & Direct & 0.467 & 0.505 & 0.528 & 0.585 & 0.344 & 0.391 & 0.450 & 0.485 \\
Claude-4.7-Opus & Rationale-first & 0.437 & 0.475 & 0.536 & 0.589 & 0.368 & 0.415 & 0.527 & 0.562 \\
\midrule
Qwen3.6-Plus & Direct & 0.467 & 0.513 & 0.502 & 0.555 & 0.342 & 0.390 & 0.354 & 0.395 \\
Qwen3.6-Plus & Rationale-first & 0.483 & 0.536 & 0.508 & 0.559 & 0.356 & 0.405 & 0.380 & 0.421 \\
\bottomrule
\end{tabular*}
\caption{Per-domain transfer ranking across the eight main runs. Columns
report candidate-projected MRR and NDCG@5 within each broad area. Best
and second-best results in each column are shown in bold and underlined,
respectively; ties receive the same marking.}
\label{tab:per-domain-transfer}
\end{table*}

\makeatletter
\setlength{\@dblfptop}{0pt}
\setlength{\@dblfpsep}{8pt}
\setlength{\@dblfpbot}{0pt plus 1fil}
\makeatother

\begin{table*}[!t]
\centering
\footnotesize
\setlength{\tabcolsep}{5.0pt}
\textbf{(a) Published-at-Target}\par\vspace{1pt}
\begin{tabular}{llccccc}
\toprule
\multirow{2}{*}{\textbf{Model}} & \multirow{2}{*}{\textbf{Prompt}} & \multicolumn{3}{c}{\textbf{Triage decision}} & \multicolumn{2}{c}{\textbf{Branch assessment}} \\
\cmidrule(lr){3-5} \cmidrule(lr){6-7}
 &  & \textbf{Acc.} & \textbf{F1} & \textbf{F-Rej.} & \textbf{Q-F1} & \textbf{Joint}\\
\midrule
\multirow{2}{*}{GPT-5.5} & Direct & \underline{0.879} & \underline{0.936} & \underline{0.121} & \underline{0.928} & \underline{0.866} \\
 & Rationale-first & 0.871 & 0.931 & 0.129 & 0.927 & 0.864 \\
\midrule
\multirow{2}{*}{DeepSeek-V4-Pro} & Direct & 0.811 & 0.896 & 0.188 & 0.892 & 0.805 \\
 & Rationale-first & 0.796 & 0.886 & 0.204 & 0.886 & 0.795 \\
\midrule
\multirow{2}{*}{Claude-4.7-Opus} & Direct & 0.858 & 0.924 & 0.139 & 0.912 & 0.839 \\
 & Rationale-first & 0.826 & 0.904 & 0.170 & 0.902 & 0.822 \\
\midrule
\multirow{2}{*}{Qwen3.6-Plus} & Direct & \textbf{0.890} & \textbf{0.942} & \textbf{0.110} & \textbf{0.941} & \textbf{0.889} \\
 & Rationale-first & 0.861 & 0.925 & 0.139 & 0.925 & 0.861 \\
\bottomrule
\end{tabular}

\vspace{2pt}
\textbf{(b) Caliber-Surplus}\par\vspace{1pt}
\begin{tabular}{llccccc}
\toprule
\multirow{2}{*}{\textbf{Model}} & \multirow{2}{*}{\textbf{Prompt}} & \multicolumn{3}{c}{\textbf{Triage decision}} & \multicolumn{2}{c}{\textbf{Branch assessment}} \\
\cmidrule(lr){3-5} \cmidrule(lr){6-7}
 &  & \textbf{Acc.} & \textbf{F1} & \textbf{F-Rej.} & \textbf{Q-F1} & \textbf{Joint} \\
\midrule
\multirow{2}{*}{GPT-5.5} & Direct & \textbf{0.874} & \textbf{0.933} & \textbf{0.126} & \textbf{0.470} & \textbf{0.307} \\
 & Rationale-first & \underline{0.871} & \underline{0.931} & 0.129 & \underline{0.425} & \underline{0.270} \\
\midrule
\multirow{2}{*}{DeepSeek-V4-Pro} & Direct & 0.806 & 0.892 & 0.194 & 0.112 & 0.059 \\
 & Rationale-first & 0.791 & 0.883 & 0.208 & 0.082 & 0.043 \\
\midrule
\multirow{2}{*}{Claude-4.7-Opus} & Direct & 0.713 & 0.833 & 0.284 & 0.291 & 0.170 \\
 & Rationale-first & 0.739 & 0.850 & 0.257 & 0.229 & 0.129 \\
\midrule
\multirow{2}{*}{Qwen3.6-Plus} & Direct & 0.870 & 0.930 & \underline{0.128} & 0.014 & 0.007 \\
 & Rationale-first & 0.846 & 0.917 & 0.151 & 0.016 & 0.008 \\
\bottomrule
\end{tabular}
\caption{Complete all-send results. Published-at-Target (a) remains
strong, whereas Caliber-Surplus (b) has weak send-side caliber
discrimination despite high triage accuracy. Best and second-best
results in each panel and column are shown in bold and underlined,
respectively; lower is better for F-Rej.}
\label{tab:send-scenario-results}
\label{tab:published-target-results}
\label{tab:caliber-surplus-results}
\end{table*}

\begin{table*}[!t]
\centering
\footnotesize
\setlength{\tabcolsep}{5.0pt}
\textbf{(a) Caliber-Deficit}\par\smallskip
\begin{tabular}{llccccccc}
\toprule
\multirow{2}{*}{\textbf{Model}} & \multirow{2}{*}{\textbf{Prompt}} & \multicolumn{3}{c}{\textbf{Triage decision}} & \multicolumn{2}{c}{\textbf{Branch assessment}} & \multicolumn{2}{c}{\textbf{Transfer ranking}} \\
\cmidrule(lr){3-5} \cmidrule(lr){6-7} \cmidrule(lr){8-9}
 &  & \textbf{Acc.} & \textbf{F1} & \textbf{F-Send} & \textbf{R-F1} & \textbf{Joint} & \textbf{MRR} & \textbf{NDCG@5} \\
\midrule
\multirow{2}{*}{GPT-5.5} & Direct & 0.603 & 0.753 & 0.397 & \textbf{0.663} & \textbf{0.495} & \textbf{0.409} & \textbf{0.451} \\
 & Rationale-first & 0.605 & 0.754 & 0.395 & \underline{0.657} & \underline{0.489} & \underline{0.406} & \underline{0.448} \\
\midrule
\multirow{2}{*}{DeepSeek-V4-Pro} & Direct & \underline{0.640} & \underline{0.781} & \underline{0.360} & 0.612 & 0.441 & 0.375 & 0.422 \\
 & Rationale-first & \textbf{0.660} & \textbf{0.796} & \textbf{0.339} & 0.612 & 0.440 & 0.383 & 0.431 \\
\midrule
\multirow{2}{*}{Claude-4.7-Opus} & Direct & 0.547 & 0.707 & 0.448 & 0.577 & 0.406 & 0.321 & 0.350 \\
 & Rationale-first & 0.578 & 0.732 & 0.417 & 0.567 & 0.396 & 0.326 & 0.354 \\
\midrule
\multirow{2}{*}{Qwen3.6-Plus} & Direct & 0.445 & 0.616 & 0.555 & 0.458 & 0.297 & 0.263 & 0.291 \\
 & Rationale-first & 0.499 & 0.665 & 0.501 & 0.513 & 0.345 & 0.294 & 0.328 \\
\bottomrule
\end{tabular}

\vspace{2pt}
\textbf{(b) Scope-Mismatch}\par\smallskip
\begin{tabular}{llccccccc}
\toprule
\multirow{2}{*}{\textbf{Model}} & \multirow{2}{*}{\textbf{Prompt}} & \multicolumn{3}{c}{\textbf{Triage decision}} & \multicolumn{2}{c}{\textbf{Branch assessment}} & \multicolumn{2}{c}{\textbf{Transfer ranking}} \\
\cmidrule(lr){3-5} \cmidrule(lr){6-7} \cmidrule(lr){8-9}
 &  & \textbf{Acc.} & \textbf{F1} & \textbf{F-Send} & \textbf{R-F1} & \textbf{Joint} & \textbf{MRR} & \textbf{NDCG@5} \\
\midrule
\multirow{2}{*}{GPT-5.5} & Direct & 0.956 & 0.978 & 0.044 & 0.964 & 0.930 & \underline{0.637} & \underline{0.701} \\
 & Rationale-first & 0.960 & 0.980 & 0.040 & 0.964 & 0.930 & \textbf{0.642} & \textbf{0.704} \\
\midrule
\multirow{2}{*}{DeepSeek-V4-Pro} & Direct & \underline{0.976} & \underline{0.988} & 0.023 & 0.980 & 0.960 & 0.556 & 0.631 \\
 & Rationale-first & \textbf{0.980} & \textbf{0.990} & 0.020 & \textbf{0.982} & \underline{0.964} & 0.563 & 0.633 \\
\midrule
\multirow{2}{*}{Claude-4.7-Opus} & Direct & 0.972 & 0.986 & \underline{0.019} & \underline{0.981} & 0.962 & 0.573 & 0.634 \\
 & Rationale-first & 0.974 & 0.987 & \textbf{0.017} & \textbf{0.982} & \textbf{0.965} & 0.594 & 0.654 \\
\midrule
\multirow{2}{*}{Qwen3.6-Plus} & Direct & 0.954 & 0.976 & 0.046 & 0.966 & 0.935 & 0.582 & 0.648 \\
 & Rationale-first & 0.948 & 0.974 & 0.039 & 0.961 & 0.925 & 0.580 & 0.645 \\
\bottomrule
\end{tabular}
\caption{Complete reject-side results. Caliber-Deficit (a) is the harder
within-field regime, whereas Scope-Mismatch (b) remains consistently
strong. Best and second-best results in each panel and column are shown
in bold and underlined, respectively; lower is better for F-Send.}
\label{tab:reject-scenario-results}
\label{tab:caliber-deficit-results}
\label{tab:scope-mismatch-results}
\end{table*}

\subsection{Broad-Area Analyses}
\label{sec:appendix-c3}
The full broad-area breakdowns appear in
Tables~\ref{tab:per-domain-decision} and \ref{tab:per-domain-transfer}.
The separate output-compliance analysis appears with its discussion in
main-text Table~\ref{tab:transfer-compliance}.

\begin{figure*}[!t]
\centering
\includegraphics[width=\textwidth]{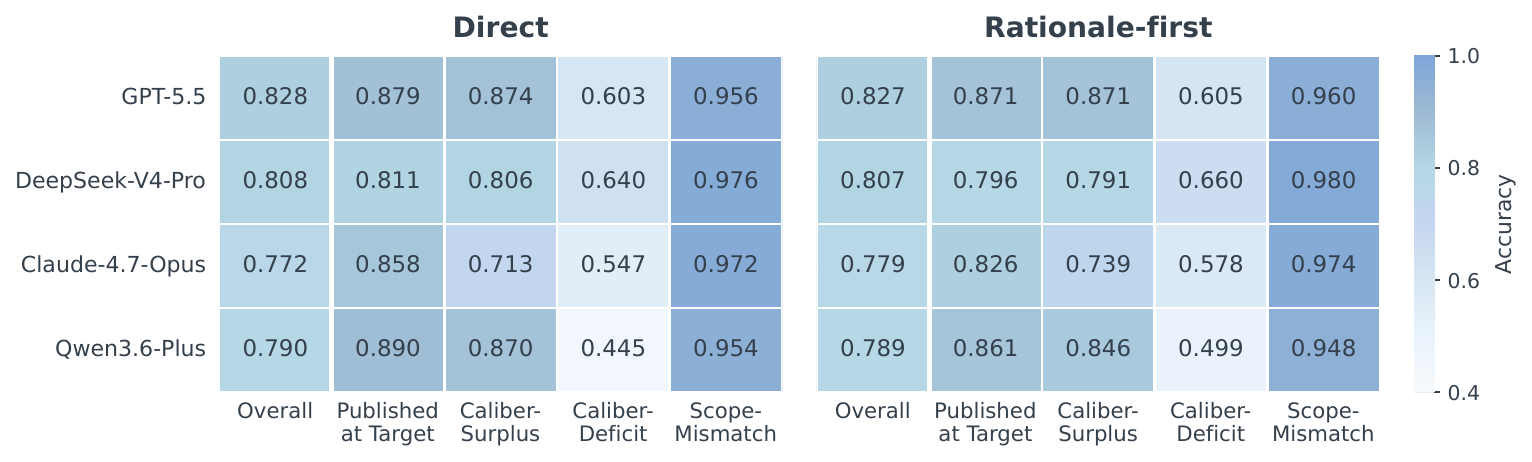}
\caption{Overall and scenario-wise desk-triage accuracy across the eight main model configurations, separated into \emph{Direct} (left) and \emph{Rationale-first} (right) panels.
The weakest cells remain concentrated in the caliber-deficit column, highlighting that within-field caliber mismatch is the most difficult desk-triage regime.}
\label{fig:scenario-heatmap}
\end{figure*}

\paragraph{Decision Quality by Area.}
Table~\ref{tab:per-domain-decision} reports every model--prompt pair.
Biology is consistently strongest, while the lower joint scores in
Materials Science show that the disciplinary gap extends beyond the
binary desk decision.

\paragraph{Transfer Quality by Area.}
Table~\ref{tab:per-domain-transfer} gives the corresponding ranking
breakdown. Materials Science has the lowest MRR and NDCG@5 for every
model--prompt pair, whereas Biology and Chemistry are generally
stronger.

\subsection{Scenario-Wise Breakdowns}
\label{sec:appendix-c4}
\paragraph{Scenario Overview.}
Figure~\ref{fig:scenario-heatmap} summarizes the scenario asymmetry;
Tables~\ref{tab:send-scenario-results} and
\ref{tab:reject-scenario-results} give the complete values.
Caliber-Deficit is consistently weakest, whereas Scope-Mismatch remains
strongest.

\FloatBarrier
\bibliography{pre_review_refs}

@inproceedings{kang-etal-2018-dataset,
  title = {A Dataset of Peer Reviews ({PeerRead}): Collection, Insights and {NLP} Applications},
  author = {Kang, Dongyeop and Ammar, Waleed and Dalvi, Bhavana and van Zuylen, Madeleine and Kohlmeier, Sebastian and Hovy, Eduard and Schwartz, Roy},
  booktitle = {Proceedings of the 2018 Conference of the North American Chapter of the Association for Computational Linguistics: Human Language Technologies, Volume 1 (Long Papers)},
  year = {2018},
  address = {New Orleans, Louisiana},
  publisher = {Association for Computational Linguistics},
  pages = {1647--1661},
  doi = {10.18653/v1/N18-1149},
  url = {https://aclanthology.org/N18-1149/}
}

@inproceedings{beltagy-etal-2019-scibert,
  title = {{SciBERT}: A Pretrained Language Model for Scientific Text},
  author = {Beltagy, Iz and Lo, Kyle and Cohan, Arman},
  booktitle = {Proceedings of the 2019 Conference on Empirical Methods in Natural Language Processing and the 9th International Joint Conference on Natural Language Processing (EMNLP-IJCNLP)},
  year = {2019},
  address = {Hong Kong, China},
  publisher = {Association for Computational Linguistics},
  pages = {3615--3620},
  doi = {10.18653/v1/D19-1371},
  url = {https://aclanthology.org/D19-1371/}
}

@inproceedings{li-etal-2020-multi-task,
  title = {Multi-task Peer-Review Score Prediction},
  author = {Li, Jiyi and Sato, Ayaka and Shimura, Kazuya and Fukumoto, Fumiyo},
  booktitle = {Proceedings of the First Workshop on Scholarly Document Processing},
  year = {2020},
  address = {Online},
  publisher = {Association for Computational Linguistics},
  pages = {121--126},
  doi = {10.18653/v1/2020.sdp-1.14},
  url = {https://aclanthology.org/2020.sdp-1.14/}
}

@inproceedings{hua-etal-2019-argument,
  title = {Argument Mining for Understanding Peer Reviews},
  author = {Hua, Xinyu and Nikolov, Mitko and Badugu, Nikhil and Wang, Lu},
  booktitle = {Proceedings of the 2019 Conference of the North American Chapter of the Association for Computational Linguistics: Human Language Technologies, Volume 1 (Long and Short Papers)},
  year = {2019},
  address = {Minneapolis, Minnesota},
  publisher = {Association for Computational Linguistics},
  pages = {2131--2137},
  doi = {10.18653/v1/N19-1219},
  url = {https://aclanthology.org/N19-1219/}
}

@inproceedings{cohan-etal-2020-specter,
  title = {{SPECTER}: Document-level Representation Learning using Citation-informed Transformers},
  author = {Cohan, Arman and Feldman, Sergey and Beltagy, Iz and Downey, Doug and Weld, Daniel S.},
  booktitle = {Proceedings of the 58th Annual Meeting of the Association for Computational Linguistics},
  year = {2020},
  address = {Online},
  publisher = {Association for Computational Linguistics},
  pages = {2270--2282},
  doi = {10.18653/v1/2020.acl-main.207},
  url = {https://aclanthology.org/2020.acl-main.207/}
}

@inproceedings{wang-etal-2020-reviewrobot,
  title = {{ReviewRobot}: Explainable Paper Review Generation based on Knowledge Synthesis},
  author = {Wang, Qingyun and Zeng, Qi and Huang, Lifu and Knight, Kevin and Ji, Heng and Rajani, Nazneen Fatema},
  booktitle = {Proceedings of the 13th International Conference on Natural Language Generation},
  year = {2020},
  address = {Dublin, Ireland},
  publisher = {Association for Computational Linguistics},
  pages = {384--397},
  doi = {10.18653/v1/2020.inlg-1.44},
  url = {https://aclanthology.org/2020.inlg-1.44/}
}

@article{dycke-etal-2021-preference,
  title = {Assisting Decision Making in Scholarly Peer Review: A Preference Learning Perspective},
  author = {Dycke, Nils and Simpson, Edwin and Kuznetsov, Ilia and Gurevych, Iryna},
  journal = {arXiv preprint arXiv:2109.01190},
  year = {2021},
  url = {https://arxiv.org/abs/2109.01190}
}

@article{liu-shah-2023-reviewergpt,
  title = {{ReviewerGPT}? An Exploratory Study on Using Large Language Models for Paper Reviewing},
  author = {Liu, Ryan and Shah, Nihar B.},
  journal = {arXiv preprint arXiv:2306.00622},
  year = {2023},
  url = {https://arxiv.org/abs/2306.00622}
}

@inproceedings{dycke-etal-2023-nlpeer,
  title = {{NLPeer}: A Unified Resource for the Computational Study of Peer Review},
  author = {Dycke, Nils and Kuznetsov, Ilia and Gurevych, Iryna},
  booktitle = {Proceedings of the 61st Annual Meeting of the Association for Computational Linguistics (Volume 1: Long Papers)},
  year = {2023},
  address = {Toronto, Canada},
  publisher = {Association for Computational Linguistics},
  pages = {5049--5073},
  doi = {10.18653/v1/2023.acl-long.277},
  url = {https://aclanthology.org/2023.acl-long.277/}
}

@inproceedings{singh-etal-2023-scirepeval,
  title = {{SciRepEval}: A Multi-Format Benchmark for Scientific Document Representations},
  author = {Singh, Amanpreet and D{'}Arcy, Mike and Cohan, Arman and Downey, Doug and Feldman, Sergey},
  booktitle = {Proceedings of the 2023 Conference on Empirical Methods in Natural Language Processing},
  year = {2023},
  address = {Singapore},
  publisher = {Association for Computational Linguistics},
  pages = {5548--5566},
  doi = {10.18653/v1/2023.emnlp-main.338},
  url = {https://aclanthology.org/2023.emnlp-main.338/}
}

@inproceedings{staudinger-etal-2024-analysis,
  title = {An Analysis of Tasks and Datasets in Peer Reviewing},
  author = {Staudinger, Moritz and Kusa, Wojciech and Piroi, Florina and Hanbury, Allan},
  booktitle = {Proceedings of the Fourth Workshop on Scholarly Document Processing (SDP 2024)},
  year = {2024},
  address = {Bangkok, Thailand},
  publisher = {Association for Computational Linguistics},
  pages = {257--268},
  url = {https://aclanthology.org/2024.sdp-1.24/}
}

@inproceedings{darcy-etal-2024-aries,
  title = {{ARIES}: A Corpus of Scientific Paper Edits Made in Response to Peer Reviews},
  author = {D{'}Arcy, Mike and Ross, Alexis and Bransom, Erin and Kuehl, Bailey and Bragg, Jonathan and Hope, Tom and Downey, Doug},
  booktitle = {Proceedings of the 62nd Annual Meeting of the Association for Computational Linguistics (Volume 1: Long Papers)},
  year = {2024},
  address = {Bangkok, Thailand},
  publisher = {Association for Computational Linguistics},
  pages = {6985--7001},
  doi = {10.18653/v1/2024.acl-long.377},
  url = {https://aclanthology.org/2024.acl-long.377/}
}

@inproceedings{du-etal-2024-llms,
  title = {{LLM}s Assist {NLP} Researchers: Critique Paper (Meta-)Reviewing},
  author = {Du, Jiangshu and Wang, Yibo and Zhao, Wenting and Deng, Zhongfen and Liu, Shuaiqi and Lou, Renze and Zou, Henry Peng and Venkit, Pranav Narayanan and Zhang, Nan and Srinath, Mukund and Zhang, Haoran Ranran and Gupta, Vipul and Li, Yinghui and Li, Tao and Wang, Fei and Liu, Qin and Liu, Tianlin and Gao, Pengzhi and Xia, Congying and Xing, Chen and Jiayang, Cheng and Wang, Zhaowei and Su, Ying and Shah, Raj Sanjay and Guo, Ruohao and Gu, Jing and Li, Haoran and Wei, Kangda and Wang, Zihao and Cheng, Lu and Ranathunga, Surangika and Fang, Meng and Fu, Jie and Liu, Fei and Huang, Ruihong and Blanco, Eduardo and Cao, Yixin and Zhang, Rui and Yu, Philip S. and Yin, Wenpeng},
  booktitle = {Proceedings of the 2024 Conference on Empirical Methods in Natural Language Processing},
  year = {2024},
  address = {Miami, Florida, USA},
  publisher = {Association for Computational Linguistics},
  pages = {5081--5099},
  doi = {10.18653/v1/2024.emnlp-main.292},
  url = {https://aclanthology.org/2024.emnlp-main.292/}
}

@inproceedings{zhou-etal-2024-llm,
  title = {Is {LLM} a Reliable Reviewer? A Comprehensive Evaluation of {LLM} on Automatic Paper Reviewing Tasks},
  author = {Zhou, Ruiyang and Chen, Lu and Yu, Kai},
  booktitle = {Proceedings of the 2024 Joint International Conference on Computational Linguistics, Language Resources and Evaluation (LREC-COLING 2024)},
  year = {2024},
  address = {Torino, Italia},
  publisher = {ELRA and ICCL},
  pages = {9340--9351},
  url = {https://aclanthology.org/2024.lrec-main.816/}
}

@inproceedings{jin-etal-2024-agentreview,
  title = {{AgentReview}: Exploring Peer Review Dynamics with {LLM} Agents},
  author = {Jin, Yiqiao and Zhao, Qinlin and Wang, Yiyang and Chen, Hao and Zhu, Kaijie and Xiao, Yijia and Wang, Jindong},
  booktitle = {Proceedings of the 2024 Conference on Empirical Methods in Natural Language Processing},
  year = {2024},
  address = {Miami, Florida, USA},
  publisher = {Association for Computational Linguistics},
  pages = {1208--1226},
  doi = {10.18653/v1/2024.emnlp-main.70},
  url = {https://aclanthology.org/2024.emnlp-main.70/}
}

@inproceedings{sadallah-etal-2025-good,
  title = {The Good, the Bad and the Constructive: Automatically Measuring Peer Review{'}s Utility for Authors},
  author = {Sadallah, Abdelrahman and Baumg{\"a}rtner, Tim and Gurevych, Iryna and Briscoe, Ted},
  booktitle = {Proceedings of the 2025 Conference on Empirical Methods in Natural Language Processing},
  year = {2025},
  address = {Suzhou, China},
  publisher = {Association for Computational Linguistics},
  pages = {28991--29021},
  doi = {10.18653/v1/2025.emnlp-main.1476},
  url = {https://aclanthology.org/2025.emnlp-main.1476/}
}

@inproceedings{karan-etal-2025-dataset,
  title = {A Dataset for Expert Reviewer Recommendation with Large Language Models as Zero-shot Rankers},
  author = {Karan, Vanja M. and McQuistin, Stephen and Yanagida, Ryo and Perkins, Colin and Tyson, Gareth and Castro, Ignacio and Healey, Patrick G.T. and Purver, Matthew},
  booktitle = {Proceedings of the 31st International Conference on Computational Linguistics},
  year = {2025},
  address = {Abu Dhabi, UAE},
  publisher = {Association for Computational Linguistics},
  pages = {11422--11427},
  url = {https://aclanthology.org/2025.coling-main.756/}
}

@inproceedings{purkayastha-etal-2025-lazyreview,
  title = {{LazyReview}: A Dataset for Uncovering Lazy Thinking in {NLP} Peer Reviews},
  author = {Purkayastha, Sukannya and Li, Zhuang and Lauscher, Anne and Qu, Lizhen and Gurevych, Iryna},
  booktitle = {Proceedings of the 63rd Annual Meeting of the Association for Computational Linguistics (Volume 1: Long Papers)},
  year = {2025},
  address = {Vienna, Austria},
  publisher = {Association for Computational Linguistics},
  pages = {3280--3308},
  doi = {10.18653/v1/2025.acl-long.165},
  url = {https://aclanthology.org/2025.acl-long.165/}
}

@inproceedings{lu-etal-2025-identifying,
  title = {Identifying Aspects in Peer Reviews},
  author = {Lu, Sheng and Kuznetsov, Ilia and Gurevych, Iryna},
  booktitle = {Findings of the Association for Computational Linguistics: EMNLP 2025},
  year = {2025},
  address = {Suzhou, China},
  publisher = {Association for Computational Linguistics},
  pages = {6145--6167},
  doi = {10.18653/v1/2025.findings-emnlp.326},
  url = {https://aclanthology.org/2025.findings-emnlp.326/}
}

@inproceedings{chang-etal-2025-treereview,
  title = {{TreeReview}: A Dynamic Tree of Questions Framework for Deep and Efficient {LLM}-based Scientific Peer Review},
  author = {Chang, Yuan and Li, Ziyue and Zhang, Hengyuan and Kong, Yuanbo and Wu, Yanru and So, Hayden Kwok-Hay and Guo, Zhijiang and Zhu, Liya and Wong, Ngai},
  booktitle = {Proceedings of the 2025 Conference on Empirical Methods in Natural Language Processing},
  year = {2025},
  address = {Suzhou, China},
  publisher = {Association for Computational Linguistics},
  pages = {15651--15682},
  doi = {10.18653/v1/2025.emnlp-main.790},
  url = {https://aclanthology.org/2025.emnlp-main.790/}
}

@inproceedings{ou-etal-2025-claimcheck,
  title = {{CLAIMCHECK}: How Grounded are {LLM} Critiques of Scientific Papers?},
  author = {Ou, Jiefu and Walden, William and Sanders, Kate and Jiang, Zhengping and Sun, Kaiser and Cheng, Jeffrey and Jurayj, William and Wanner, Miriam and Liang, Shaobo and Morgan, Candice and Han, Seunghoon and Wang, Weiqi and May, Chandler and Recknor, Hannah and Khashabi, Daniel and Van Durme, Benjamin},
  booktitle = {Findings of the Association for Computational Linguistics: EMNLP 2025},
  year = {2025},
  address = {Suzhou, China},
  publisher = {Association for Computational Linguistics},
  pages = {21712--21735},
  doi = {10.18653/v1/2025.findings-emnlp.1185},
  url = {https://aclanthology.org/2025.findings-emnlp.1185/}
}

@inproceedings{dycke-etal-2025-stricta,
  title = {{STRICTA}: Structured Reasoning in Critical Text Assessment for Peer Review and Beyond},
  author = {Dycke, Nils and Ze{\v{c}}evi{\'c}, Matej and Kuznetsov, Ilia and Suess, Beatrix and Kersting, Kristian and Gurevych, Iryna},
  booktitle = {Proceedings of the 63rd Annual Meeting of the Association for Computational Linguistics (Volume 1: Long Papers)},
  year = {2025},
  address = {Vienna, Austria},
  publisher = {Association for Computational Linguistics},
  pages = {22687--22727},
  doi = {10.18653/v1/2025.acl-long.1107},
  url = {https://aclanthology.org/2025.acl-long.1107/}
}

@inproceedings{lin-etal-2025-breaking,
  title = {Breaking the Reviewer: Assessing the Vulnerability of Large Language Models in Automated Peer Review Under Textual Adversarial Attacks},
  author = {Lin, Tzu-Ling and Chen, Wei-Chih and Hsiao, Teng-Fang and Liu, Hou-I and Yeh, Ya-Hsin and Chan, Yu-Kai and Lien, Wen-Sheng and Kuo, Po-Yen and Yu, Philip S. and Shuai, Hong-Han},
  booktitle = {Findings of the Association for Computational Linguistics: EMNLP 2025},
  year = {2025},
  address = {Suzhou, China},
  publisher = {Association for Computational Linguistics},
  pages = {4819--4839},
  doi = {10.18653/v1/2025.findings-emnlp.259},
  url = {https://aclanthology.org/2025.findings-emnlp.259/}
}

@article{schuemie-kors-2008-jane,
  title = {{Jane}: suggesting journals, finding experts},
  author = {Schuemie, Martijn J. and Kors, Jan A.},
  journal = {Bioinformatics},
  volume = {24},
  number = {5},
  pages = {727--728},
  year = {2008},
  doi = {10.1093/bioinformatics/btn006},
  url = {https://doi.org/10.1093/bioinformatics/btn006}
}

@article{pradhan-pal-2020-cnaver,
  title = {{CNAVER}: A Content and Network-based Academic VEnue Recommender system},
  author = {Pradhan, Tribikram and Pal, Sukomal},
  journal = {Knowledge-Based Systems},
  volume = {189},
  pages = {105092},
  year = {2020},
  doi = {10.1016/j.knosys.2019.105092},
  url = {https://doi.org/10.1016/j.knosys.2019.105092}
}

@article{pradhan-gupta-pal-2020-hasvrec,
  title = {{HASVRec}: A modularized Hierarchical Attention-based Scholarly Venue Recommender system},
  author = {Pradhan, Tribikram and Gupta, Abhinav and Pal, Sukomal},
  journal = {Knowledge-Based Systems},
  volume = {204},
  pages = {106181},
  year = {2020},
  doi = {10.1016/j.knosys.2020.106181},
  url = {https://doi.org/10.1016/j.knosys.2020.106181}
}

@article{decampos-etal-2024-explainable,
  title = {An explainable content-based approach for recommender systems: a case study in journal recommendation for paper submission},
  author = {de Campos, Luis M. and Fern{\'a}ndez-Luna, Juan M. and Huete, Juan F.},
  journal = {User Modeling and User-Adapted Interaction},
  volume = {34},
  pages = {1431--1465},
  year = {2024},
  doi = {10.1007/s11257-024-09400-6},
  url = {https://doi.org/10.1007/s11257-024-09400-6}
}

@article{aczel-szaszi-holcombe-2021-billion,
  title = {A billion-dollar donation: estimating the cost of researchers' time spent on peer review},
  author = {Aczel, Balazs and Szaszi, Barnabas and Holcombe, Alex O.},
  journal = {Research Integrity and Peer Review},
  volume = {6},
  pages = {14},
  year = {2021},
  doi = {10.1186/s41073-021-00118-2},
  url = {https://doi.org/10.1186/s41073-021-00118-2}
}

@article{primack-etal-2019-gatekeepers,
  title = {Are scientific editors reliable gatekeepers of the publication process?},
  author = {Primack, Richard B. and Regan, Tracey J. and Devictor, Vincent and Zipf, Lucy and Godet, Laurent and Loyola, Rafael and Maas, Bea and Pakeman, Robin J. and Cumming, Graeme S. and Bates, Amanda E. and Pejchar, Liba and Koh, Lian Pin},
  journal = {Biological Conservation},
  volume = {238},
  pages = {108232},
  year = {2019},
  doi = {10.1016/j.biocon.2019.108232},
  url = {https://doi.org/10.1016/j.biocon.2019.108232}
}

@inproceedings{anjum-etal-2019-pare,
  title = {{PaRe}: A Paper-Reviewer Matching Approach Using a Common Topic Space},
  author = {Anjum, Omer and Gong, Hongyu and Bhat, Suma and Hwu, Wen-Mei and Xiong, JinJun},
  booktitle = {Proceedings of the 2019 Conference on Empirical Methods in Natural Language Processing and the 9th International Joint Conference on Natural Language Processing (EMNLP-IJCNLP)},
  year = {2019},
  address = {Hong Kong, China},
  publisher = {Association for Computational Linguistics},
  pages = {518--528},
  doi = {10.18653/v1/D19-1049},
  url = {https://aclanthology.org/D19-1049/}
}

@article{garand-harman-2021-desk,
  title = {Journal Desk-Rejection Practices in Political Science: Bringing Data to Bear on What Journals Do},
  author = {Garand, James C. and Harman, Moriah},
  journal = {PS: Political Science \& Politics},
  volume = {54},
  number = {4},
  pages = {676--681},
  year = {2021},
  doi = {10.1017/S1049096521000573},
  url = {https://doi.org/10.1017/S1049096521000573}
}

@inproceedings{thorn-jakobsen-rogers-2022-factors,
  title = {What Factors Should Paper-Reviewer Assignments Rely On? Community Perspectives on Issues and Ideals in Conference Peer-Review},
  author = {Thorn Jakobsen, Terne and Rogers, Anna},
  booktitle = {Proceedings of the 2022 Conference of the North American Chapter of the Association for Computational Linguistics: Human Language Technologies},
  year = {2022},
  address = {Seattle, United States},
  publisher = {Association for Computational Linguistics},
  pages = {4810--4823},
  doi = {10.18653/v1/2022.naacl-main.354},
  url = {https://aclanthology.org/2022.naacl-main.354/}
}

@inproceedings{hossain-etal-2025-llms,
  title = {{LLM}s as Meta-Reviewers' Assistants: A Case Study},
  author = {Hossain, Eftekhar and Sinha, Sanjeev Kumar and Bansal, Naman and Knipper, R. Alexander and Sarkar, Souvika and Salvador, John and Mahajan, Yash and Guttikonda, Sri Ram Pavan Kumar and Akter, Mousumi and Hassan, Md. Mahadi and Freestone, Matthew and Williams Jr., Matthew C. and Feng, Dongji and Karmaker, Santu},
  booktitle = {Proceedings of the 2025 Conference of the Nations of the Americas Chapter of the Association for Computational Linguistics: Human Language Technologies (Volume 1: Long Papers)},
  year = {2025},
  address = {Albuquerque, New Mexico},
  publisher = {Association for Computational Linguistics},
  pages = {7763--7803},
  doi = {10.18653/v1/2025.naacl-long.395},
  url = {https://aclanthology.org/2025.naacl-long.395/}
}

@inproceedings{idahl-ahmadi-2025-openreviewer,
  title = {{OpenReviewer}: A Specialized Large Language Model for Generating Critical Scientific Paper Reviews},
  author = {Idahl, Maximilian and Ahmadi, Zahra},
  booktitle = {Proceedings of the 2025 Conference of the Nations of the Americas Chapter of the Association for Computational Linguistics: Human Language Technologies (System Demonstrations)},
  year = {2025},
  address = {Albuquerque, New Mexico},
  publisher = {Association for Computational Linguistics},
  pages = {550--562},
  doi = {10.18653/v1/2025.naacl-demo.44},
  url = {https://aclanthology.org/2025.naacl-demo.44/}
}

@inproceedings{shin-etal-2025-mind,
  title = {Mind the Blind Spots: A Focus-Level Evaluation Framework for {LLM} Reviews},
  author = {Shin, Hyungyu and Tang, Jingyu and Lee, Yoonjoo and Kim, Nayoung and Lim, Hyunseung and Cho, Ji Yong and Hong, Hwajung and Lee, Moontae and Kim, Juho},
  booktitle = {Proceedings of the 2025 Conference on Empirical Methods in Natural Language Processing},
  year = {2025},
  address = {Suzhou, China},
  publisher = {Association for Computational Linguistics},
  pages = {35630--35656},
  doi = {10.18653/v1/2025.emnlp-main.1805},
  url = {https://aclanthology.org/2025.emnlp-main.1805/}
}

@misc{openai-2026-gpt55,
  title = {{GPT-5.5} System Card},
  author = {{OpenAI}},
  year = {2026},
  howpublished = {\url{https://openai.com/index/gpt-5-5-system-card/}},
  note = {Model system card and product documentation}
}

@misc{anthropic-2026-claude47,
  title = {Introducing {C}laude {O}pus 4.7},
  author = {{Anthropic}},
  year = {2026},
  howpublished = {\url{https://www.anthropic.com/news/claude-opus-4-7}},
  note = {Official model announcement and documentation}
}

@article{zhang-etal-2025-qwen3-embedding,
  title = {{Qwen3 Embedding}: Advancing Text Embedding and Reranking Through Foundation Models},
  author = {Zhang, Yanzhao and Li, Mingxin and Long, Dingkun and Zhang, Xin and Lin, Huan and Yang, Baosong and Xie, Pengjun and Yang, An and Liu, Dayiheng and Lin, Junyang and Huang, Fei and Zhou, Jingren},
  journal = {arXiv preprint arXiv:2506.05176},
  year = {2025},
  url = {https://arxiv.org/abs/2506.05176}
}

@misc{qwen-2026-qwen36plus,
  title = {{Qwen 3.6 Plus} Model Launch},
  author = {{Qwen Team}},
  year = {2026},
  month = apr,
  howpublished = {Qwen Code documentation},
  url = {https://qwenlm.github.io/qwen-code-docs/en/blog/updates/weekly-update-2026-04-09/}
}

@article{nguyen-ahmadi-2026-survey,
  title = {{LLM}-Based Scientific Peer Review: Methods, Benchmarks, and Reliability Challenges},
  author = {Nguyen, Thi Huyen and Ahmadi, Zahra},
  journal = {arXiv preprint arXiv:2606.25057},
  year = {2026},
  url = {https://arxiv.org/abs/2606.25057}
}

@article{wang-etal-2026-ai-review,
  title = {When {AI} Reviews Science: Can We Trust the Referee?},
  author = {Wang, Jialiang and Liu, Yuchen and Xu, Hang and Hu, Kaichun and Di, Shimin and Ni, Wangze and Yue, Linan and Zhang, Min-Ling and Ren, Kui and Chen, Lei},
  journal = {The Innovation Informatics},
  volume = {2},
  number = {1},
  pages = {100030},
  year = {2026},
  doi = {10.59717/j.xinn-inform.2026.100030},
  url = {https://doi.org/10.59717/j.xinn-inform.2026.100030}
}

@article{chen-etal-2024-co2-corpus,
  title = {Large Language Model Enhanced Corpus of {CO}$_2$ Reduction Electrocatalysts and Synthesis Procedures},
  author = {Chen, Xueqing and Gao, Yang and Wang, Ludi and Cui, Wenjuan and Huang, Jiamin and Du, Yi and Wang, Bin},
  journal = {Scientific Data},
  volume = {11},
  pages = {347},
  year = {2024},
  doi = {10.1038/s41597-024-03180-9},
  url = {https://doi.org/10.1038/s41597-024-03180-9}
}

@inproceedings{zhang-etal-2026-cite,
  title = {{CITE}: Benchmarking Heterogeneous Text-Attributed Graph Models},
  author = {Zhang, Chenghao and Long, Qingqing and Wang, Ludi and Cui, Wenjuan and Yu, Jianjun and Du, Yi},
  booktitle = {Proceedings of the 64th Annual Meeting of the Association for Computational Linguistics (Volume 1: Long Papers)},
  year = {2026},
  address = {San Diego, California, United States},
  publisher = {Association for Computational Linguistics},
  pages = {31426--31448},
  doi = {10.18653/v1/2026.acl-long.1449},
  url = {https://aclanthology.org/2026.acl-long.1449/}
}

@misc{deepseek-2026-v4,
  title = {{DeepSeek V4} Preview Release},
  author = {{DeepSeek}},
  year = {2026},
  howpublished = {\url{https://api-docs.deepseek.com/news/news260424}},
  note = {Official release note for the public {DeepSeek V4} family, including {V4-Pro}}
}

@inproceedings{pan-etal-2026-beyond,
  title = {Beyond Paper-to-Paper: Structured Profiling and Rubric Scoring for Paper-Reviewer Matching},
  author = {Pan, Yicheng and Ning, Zhiyuan and Wang, Ludi and Du, Yi},
  booktitle = {2026 International Joint Conference on Neural Networks (IJCNN)},
  year = {2026},
  address = {Maastricht, Netherlands},
  publisher = {IEEE},
  pages = {1--7},
  doi = {10.1109/IJCNN69854.2026.11729273},
  url = {https://doi.org/10.1109/IJCNN69854.2026.11729273}
}

@article{weng-etal-2026-deepreviewer,
  title = {{DeepReviewer} 2.0: A Traceable Agentic System for Auditable Scientific Peer Review},
  author = {Weng, Yixuan and Zhu, Minjun and Xie, Qiujie and Ning, Zhiyuan and Li, Shichen and Lu, Panzhong and Lin, Zhen and Gu, Enhao and Sun, Qiyao and Zhang, Yue},
  journal = {arXiv preprint arXiv:2604.09590},
  year = {2026},
  url = {https://arxiv.org/abs/2604.09590}
}

@article{xiao-etal-2025-interdisciplinary,
  title = {Interdisciplinary Fairness in Imbalanced Research Proposal Topic Inference: A Hierarchical Transformer-based Method with Selective Interpolation},
  author = {Xiao, Meng and Wu, Min and Qiao, Ziyue and Fu, Yanjie and Ning, Zhiyuan and Du, Yi and Zhou, Yuanchun},
  journal = {ACM Transactions on Knowledge Discovery from Data},
  volume = {19},
  number = {2},
  pages = {1--21},
  year = {2025},
  doi = {10.1145/3671149},
  url = {https://doi.org/10.1145/3671149}
}

@inproceedings{cai-etal-2023-resolving,
  title = {Resolving the Imbalance Issue in Hierarchical Disciplinary Topic Inference via {LLM}-based Data Augmentation},
  author = {Cai, Xunxin and Xiao, Meng and Ning, Zhiyuan and Zhou, Yuanchun},
  booktitle = {2023 IEEE International Conference on Data Mining Workshops (ICDMW)},
  year = {2023},
  address = {Shanghai, China},
  publisher = {IEEE},
  pages = {1424--1429},
  doi = {10.1109/ICDMW60847.2023.00181},
  url = {https://doi.org/10.1109/ICDMW60847.2023.00181}
}
\end{document}